\documentclass[11pt]{article}

\usepackage{jheppub}
\usepackage{amsmath,amssymb}
\usepackage{tikz-cd}
\usepackage{multicol}
\usepackage{mathrsfs}
\usepackage{circuitikz}

\newcommand{\be}{\begin{equation}}
\newcommand{\ee}{\end{equation}}
\newcommand{\bea}{\begin{eqnarray}}
\newcommand{\eea}{\end{eqnarray}}

\newcommand{\ba}{\begin{aligned}}
\newcommand{\ea}{\end{aligned}}
\newcommand{\p}{\partial}

\numberwithin{equation}{section}

\title{Notes on stress tensor correlators in AdS$_3$/CFT$_2$ and Flat$_3$/CCFT$_2$}

\author[a,b]{Boyang Yu}

\affiliation[a]{School of Mathematics and Maxwell Institute for Mathematical Sciences, University of Edinburgh, Edinburgh EH9 3FD, UK}
\affiliation[b]{Center for High Energy Physics, Peking University, No.5 Yiheyuan Rd, Beijing 100871, P.R. China}

\emailAdd{v1byu33@ed.ac.uk}
\abstract{We study correlation functions of stress tensors in   AdS$_3$/CFT$_2$ and Flat$_3$/CCFT$_2$. Particular attention is paid to the dependence on the choice of representations in CFT$_2$ including the standard highest weight representation and the flipped representation, which is relevant for the ultra-relativistic contraction. On the gravitational side, we reproduce these correlators using Virasoro and BMS$_3$ coadjoint orbit quantization. Within AdS$_3$/CFT$_2$, primary states in the two representations are obtained from different polarizations of the reparametrization modes. This can be explained as a choice of pole prescription for the inverse of the quadratic kernel in Lorentzian signature. The stress tensor correlators for generic normal orbits agree with the expectation values in the corresponding primary states. Within the
canonical quantization scheme adopted here, the normal-orbit calculation gives different quantum shifts of the central charges in the two representations. The vacuum orbit is treated separately through its one-loop exact character. At the classical level, holographic renormalization in AdS$_3$ provides an independent derivation of the propagators. It is found that the Feynman
propagators in both representations satisfy the same Ward identities. We also discuss the subtleties associated with matter flux through future null infinity in flat gravity coupled to matter.
}

\begin{document}
\maketitle

\section{Introduction}
The AdS/CFT correspondence gives a concrete realization of holography by relating quantum gravity in asymptotically anti-de Sitter spacetimes to conformal field theories on their boundaries \cite{Maldacena:1997re,Gubser:1998bc,Witten:1998qj}. In three bulk dimensions, this relation is especially tractable because Brown--Henneaux boundary conditions identify the asymptotic symmetry algebra of AdS$_3$ gravity with two copies of the Virasoro algebra \cite{Brown:1986nw}. A parallel problem is to formulate holography for asymptotically flat spacetimes, where the relevant asymptotic symmetries are of Bondi--Metzner--Sachs (BMS) type \cite{Bondi:1962px,Sachs:1962wk,Sachs:1962zza}. The centrally extended BMS$_3$ algebra can be obtained either directly from the flat gravitational phase space \cite{Barnich:2006av,Barnich:2010eb} or as an  ultra-relativistic (UR) contraction of the two Virasoro algebras \cite{Bagchi:2009my,Bagchi:2012cy}. This contraction motivates the relation between Flat$_3$ gravity and two dimensional Carrollian conformal field theories (CCFTs). The Carrollian geometry underlying this relation and its relation to BMS
symmetry are developed in \cite{Duval:2014uva,Duval:2014lpa,Duval:2014uoa,Hartong:2015xda,Hartong:2015usd,Ciambelli:2019lap}.

Within the broader comparison between AdS$_3$/CFT$_2$ and Flat$_3$/CCFT$_2$ holography, stress-tensor correlation functions provide a  stringent test of the holographic dictionary. In AdS gravity, connected boundary correlators of  stress tensors follow from functional derivatives of the renormalized on-shell action
with respect to boundary sources \cite{Balasubramanian:1999re,deHaro:2000vlm,Skenderis:2002wp}. On the field theory side, vacuum stress tensor correlators in a two-dimensional CFT are fixed  by the Virasoro Ward identities and the central charges \cite{Belavin:1984vu}. The flat-space analogue has a similar structure. Holographic calculations in asymptotically flat three-dimensional gravity reproduce the BMS$_3$/CCFT$_2$ Ward identities and stress-tensor correlators, thereby providing a sensitive test of the flat holographic dictionary \cite{Fareghbal:2013ifa,Bagchi:2015wna,Bagchi:2019xfx}. Although the classical phase space and asymptotic symmetry algebra of Flat$_3$ gravity arise smoothly from the flat limit of AdS$_3$ gravity, the same limit is considerably more subtle at the level of quantum correlation functions. In particular, a naive contraction of AdS$_3$/CFT$_2$ stress tensor correlators does not directly reproduce the correlators in CCFT$_2$.

The obstruction lies in the representation carried through the contraction.  Under the conventional UR contraction, a CFT$_2$ module that is highest weight in both Virasoro sectors contracts naturally to an induced BMS$_3$ module.
The induced representation is unitary, and its relation to the BMS$_3$ coadjoint action
is discussed in \cite{Barnich:2014kra,Barnich:2015uva}. By contrast,
the BMS$_3$ highest weight representation  follows from the UR limit of a flipped representation in CFT$_2$ \cite{Hao:2021urq}. A smooth flat limit of the bulk geometry therefore does not by itself guarantee a compatible limit of the boundary state. Scattering amplitudes illustrate the sector in which
the conventional flat limit works well. The scattering matrix must act unitarily on the Hilbert
space of asymptotic states, which are naturally organized in the induced representation. Explicit calculations show that suitable flat limits of AdS Witten
diagrams reproduce scattering amplitudes and their Carrollian
boundary correlators \cite{Bagchi:2023fbj,Alday:2024yyj}. However, as pointed out in \cite{Aggarwal:2025hji}, there are many cases in which gravitational computations in flat spacetime agree with the highest weight CCFT$_2$. Examples include holographic entanglement entropy \cite{Bagchi:2014iea,Jiang:2017ecm}, torus partition functions \cite{Merbis:2019wgk,Cotler:2024cia,Simon:2024dwm} and stress tensor correlators \cite{Bagchi:2015wna} \footnote{Rigorously speaking, the torus partition function could fit either an induced or highest weight representation depending on the regularization scheme.}. Understanding how these highest weight observables can be obtained from a flat or UR limit requires a careful treatment of the flipped representation in the parent  AdS$_3$/CFT$_2$ theory.

In this work, we make the representation dependence explicit for stress tensor correlators and identify the prescription required to obtain the CCFT$_2$ highest weight result from the AdS$_3$ side. We first compare cylinder stress tensor correlators in the ordinary and flipped CFT representations. We retain the distributional terms that distinguish the two Lorentzian prescriptions and show that the associated time-ordered correlators satisfy the same Ward equation.
We then consider the UR limit and compare it with intrinsic computations of CCFT correlators. The flipped parent reproduces the highest
weight correlators in CCFT. The induced vacuum conditions, however, do not provide a universal expression for the $MN$ and $NN$ correlators. On the other hand, in order for a direct UR limit of highest weight CFT correlators to be well defined, $c\pm\bar c$ need to remain finite in the limit. The resulting correlators depend on the finite value of $c+\bar c$, which is data extrinsic to the CCFT.

We next reproduce these correlators from the gravity side utilizing the Virasoro and BMS$_3$ geometric actions developed in \cite{Cotler:2018zff,Merbis:2019wgk}. 
When quantizing the action, we can choose the polarization of the barred boundary graviton modes, leading to a realization of different representations in CFT. For a
generic normal orbit, a specified free theory yields the correlators in the corresponding primary state and gives a finite oscillator shift of the central
charges. The vacuum orbit requires a separate treatment because the quotient is     by $PSL(2,\mathbb R)$ rather than $U(1)$. To compute the vacuum correlators exactly, it is enough to know how the central charges are corrected by quantum effects in different representations, which can be obtained by studying the torus partition function.
Finally, we reproduce the correlators through holographic renormalization  in Bondi gauge and comment on the additional subtleties that appear in the variational problem of flat gravity coupled to matter field. 

The paper is organized as follows. Section \ref{sec:boundary} provides boundary field theory computations of stress tensor correlators in CFT$_2$ and CCFT$_2$ in different representations.
Section \ref{sec:geometric} 
studies the corresponding Euclidean and Lorentzian propagators in terms of boundary gravitons in three dimensional Einstein gravity. We show how to translate representation dependence into annihilation conditions of boundary graviton modes and reproduce correlators consistent with the field theory analysis. The one-loop correction is  carefully discussed.
Section \ref{sec:hren} gives an independent holographic renormalization check in Bondi gauge and isolates the assumptions entering the flat and matter-coupled variational principles.
We end up with conclusions in section~\ref{sec:con}. The appendices collect the
correlators in primary states and the regularized flipped vacuum character.

\section{Boundary field theory and representation dependence}\label{sec:boundary}
In this section, we first compare correlators of stress tensors in CFT$_2$ in the highest weight  and flipped representations. We then turn to CCFT$_2$. As in the CFT case, correlators in highest weight CCFT$_2$ admit a universal expression which agrees with the UR limit of the flipped CFT$_2$ results. In the induced representation, an intrinsic derivation of the correlators is subtle, because the supertranslation conditions alone do not specify the action of the superrotation generators $\mathcal L_n$ on the reference state. We will discuss the UR limit of the highest weight CFT correlators instead.   

\subsection{Correlators in CFT$_2$}

Consider a CFT$_2$ defined on the Euclidean cylinder parametrized by coordinates $w=\tau+i\varphi,\varphi\sim\varphi+2\pi$. The stress tensors $T(w)$ and $\bar T(\bar w)$ ($\bar w=w^*$ on the ordinary real Euclidean slice) can be expanded as
\be\label{cftmode}
T(w)+\frac{c}{24}=\sum_n e^{-n(\tau+i\varphi)}L_n\,,\quad \bar T(\bar w)+\frac{\bar c}{24}=\sum_ne^{-n(\tau-i\varphi)}\bar L_n\,.
\ee
When promoted to  operators, the coefficients $L_n$ and $\bar L_n$ satisfy the following Virasoro algebra
\be\ba\label{vir}
[L_m,L_n]&=(m-n)L_{m+n}+\frac{c}{12}(m^3-m)\delta_{m,-n}\,,\\
[\bar L_m,\bar L_n]&=(m-n)\bar L_{m+n}+\frac{\bar c}{12}(m^3-m)\delta_{m,-n}\,.
\ea
\ee
\paragraph{Highest weight representation}
In the highest weight representation, the vacuum state satisfies
\be 
L_n|0\rangle_{HW}=\bar L_n|0\rangle_{HW}=0\,,\quad n\geq-1\,.
\ee
Using \eqref{cftmode} and \eqref{vir}, we can compute the \textit{connected} Euclidean correlators of stress tensors in the highest weight vacuum as
\be\ba\label{TT-cft}
\langle T(w_1)T(w_2)\rangle_{HW}&=\sum_{n>1}\frac{c}{12}(n^3-n)e^{-n(\tau_{12}+i\varphi_{12})}=\frac{c}{32\sinh^4\frac{\tau_{12}+i\varphi_{12}}{2}}\,,\\
\langle\bar T(\bar w_1)\bar T(\bar w_2)\rangle_{HW}&=\sum_{n>1}\frac{\bar c}{12}(n^3-n)e^{-n(\tau_{12}-i\varphi_{12})}=\frac{\bar c}{32\sinh^4\frac{\tau_{12}-i\varphi_{12}}{2}}\,.
\ea
\ee
The displayed mode sums converge in the time ordered domain $\tau_1>\tau_2$ on the ordinary Euclidean slice. The complete region of convergence is given by $\mathcal C_1=\{(\tau_{12},\varphi_{12})|\text{Re}\,\tau_{12}>|\text{Im}\,\varphi_{12}|\}$. In particular,
the analytic continuation of \eqref{TT-cft} to Lorentzian correlators can be obtained by letting $\tau_i=\epsilon_i+it_i$ and the result becomes
\be\ba\label{TT-cft-L}
\langle T(\epsilon_1+it_1+i\varphi_1)T(\epsilon_2+it_2+i\varphi_2)\rangle_{HW}&=\frac{c}{32\sin^4\frac{x^+_{12}-i0^+}{2}}\,,\\
\langle\bar T(\epsilon_1+it_1-i\varphi_1)\bar T(\epsilon_2+it_2-i\varphi_2)\rangle_{HW}&=\frac{\bar c}{32\sin^4\frac{x^-_{12}-i0^+}{2}}\,,
\ea
\ee
where $x^\pm=t\pm\varphi$ and $i0^+$ denotes the distributional limit
$\epsilon_{12}\to0^+$ after smearing with smooth test functions. 
Using the above Wightman correlators \eqref{TT-cft-L}, we can define different kinds of propagators, e.g. retarded, advanced  and Feynman propagators. More explicitly, we let $G_+(x^+_{12})=\langle T_1T_2\rangle,G_-(x^+_{12})=\langle T_2T_1\rangle$, with similar definitions for the right moving counterparts $\bar G_\pm(x^-_{12})$. Here $T_i$ and $\bar T_i$ denote the two chiral stress tensor
operators at $(t_i,\varphi_i)$ on the Lorentzian cylinder. Then we have
\be
G_\pm (x^+_{12})=\frac{c}{32\sin^4\frac{x^+_{12}\mp i0^+}{2}}\,, \quad \bar G_\pm(x^-_{12})=\frac{\bar c}{32\sin^4\frac{x^-_{12}\mp i0^+}{2}}\,.
\ee
The Feynman propagators are given by
\be\ba\label{Feyn-HW}
G_{\text{F}}&\equiv\theta(t_{12})G_++\theta(t_{21})G_-=\frac{c}{32\sin^4\frac{x_{12}^+- i0^+ \operatorname{sign}(t_{12})}{2}}\,,\\
\bar G_{\text{F}}&\equiv\theta(t_{12})\bar G_++\theta(t_{21})\bar G_-=\frac{\bar c}{32\sin^4\frac{x_{12}^-- i0^+ \operatorname{sign}(t_{12})}{2}}\,.
\ea
\ee
\paragraph{Flipped representation}
Now we consider the flipped representation which is equivalent to the highest weight representation with respect to $(L_n,-\bar L_{-n})$. More precisely, under the algebra isomorphism $\tilde{\bar L}_n=-\bar L_{-n}$, we have
\be
[\tilde{\bar L}_m,\tilde{\bar L}_n]=(m-n)\tilde{\bar L}_{m+n}+\frac{\tilde{{\bar c}}}{12}(m^3-m)\delta_{m,-n}\,,
\ee
where $\tilde{\bar c}=-\bar c$. The flipped vacuum is defined via
\be
L_n|0\rangle_F=\tilde{\bar L}_{n}|0\rangle_F=0\,,\quad n\geq-1\,.
\ee
With the standard adjoint, the barred module is lowest weight in the original generators and
does not carry a positive definite norm. 
Let us reconsider correlators of stress tensors in the flipped vacuum of CFT$_2$. The left sector remains the same as \eqref{TT-cft} provided the summation converges. However, the right moving correlator changes to
\be\label{TT-flip-sum}
\langle\bar T(\bar w_1)\bar T(\bar w_2)\rangle_F=\sum_{n<-1}\frac{\bar c}{12}(n^3-n)e^{-n(\tau_{12}-i\varphi_{12})}=\sum_{n>1}\frac{-\bar c}{12}(n^3-n)e^{n(\tau_{12}-i\varphi_{12})}\,.
\ee
The sum diverges on the ordinary Euclidean slice with $\tau_{12}>0,\varphi_{12}\in\mathbb R$. The common convergence domain of the $TT$ and $\bar T\bar T$ mode sums in the flipped vacuum is $\mathcal C_2=\{(\tau_{12},\varphi_{12})|\text{Im}\,\varphi_{12}<-|\text{Re}\,\tau_{12}|\}$. Here $w$ and $\bar w$ are treated as independent complex variables. It is easy to see that $\mathcal{C}_1\cap\mathcal{C}_2= \varnothing$. 
We call the slice with imaginary $\tau$ and $\varphi$ the flipped Euclidean regime. Set $\tau=it$ and $\varphi=i\phi$ with $t,\phi\in\mathbb R$. Then
\be
z=e^{it-\phi}\,,\quad \bar z=e^{it+\phi}=(z^*)^{-1}\,,
\ee
and $ds^2=-dt^2-d\phi^2$. The flipped sums converge for the ordering $\phi_{12}<0$. The Lorentzian Wightman functions are obtained as boundary values from $\mathcal C_2$.
Using $\tau_{12}=it_{12},\varphi_{12}\to\varphi_{12}-i0^+$, we get
\be\label{TT-flip}
\langle T(w_1)T(w_2)\rangle_F=\frac{c}{32\sin^4\frac{x^+_{12}-i0^+}{2}}\,,\quad \langle\bar T(\bar w_1)\bar T(\bar w_2)\rangle_F=\frac{-\bar c}{32\sin^4\frac{x^-_{12}+i0^+}{2}}\,.
\ee
We can still construct Wightman functions of different orders as before. The left moving sector remains the same and we use $\bar G^F_\pm$ to denote the right moving Wightman functions in the flipped vacuum. With these, the Feynman propagator in the flipped vacuum can be defined as
\be\label{Feyn-flip}
\bar G^F_{\text{F}}\equiv\theta(t_{12})\bar G^F_++\theta(t_{21})\bar G_-^F=\frac{-\bar c}{32\sin^4\frac{x^-_{12}+i0^+\operatorname{sign}(t_{12})}{2}}\,.
\ee
Despite their different signs and pole prescriptions, both $\bar G^F_{\text{F}}$ and $\bar G_{\text{F}}$ satisfy the same differential equation:
\be\label{diffeq:Feyn}
\p_{x^+_1}\bar G_{\text{F}}=\p_{x^+_1}\bar G_{\text{F}}^F=\frac{i\pi\bar c}{12}\delta(t_{12})(\p_{\varphi_1}^3+\p_{\varphi_1})\delta_{2\pi}(\varphi_{12})\,,
\ee
where $\delta_{2\pi}(x)=\sum_{k\in\mathbb Z}\delta(x-2\pi k)$.
To prove this, we first note that $\p_{x_1^+}$ acts only on the theta functions since the Wightman functions depend only on $x_{12}^-$. Therefore, we have
\be\label{eq1}
\p_{x^+_1}\bar G_{\text{F}}=\frac{\delta(t_{12})}{2}\left(\bar G_+-\bar G_-\right)\,.
\ee
Using 
\be
\cot\frac{x_{12}^--i0^+}{2}-\cot\frac{x_{12}^-+i0^+}{2}=4\pi i\delta_{2\pi}(x_{12}^-)\,,
\ee
and 
\be
\frac{1}{\sin^4\frac{x}{2}}=-\frac{4}{3}(\p_x^3+\p_x)\cot\frac{x}{2}\,,
\ee
one obtains
\be\label{eq2}
\bar G_+(x_{12}^-)-\bar G_-(x_{12}^-)=-\frac{\pi i\bar c}{6}(\p^3_{x_1^-}+\p_{x_1^-})\delta_{2\pi}(x_{12}^-)\,.
\ee
Combining \eqref{eq1} with \eqref{eq2} gives the first identity in \eqref{diffeq:Feyn}. Repeating the calculation
with the reversed barred prescription gives the second identity. 
As we will see later, \eqref{diffeq:Feyn} is the Ward identity for the stress tensor correlator one gets from holographic renormalization. 

\subsection{Correlators in CCFT$_2$}
For a CCFT$_2$ defined on the Lorentzian cylinder parametrized by coordinates $(u,\varphi)$, mode expansions of stress tensors $M$ and $N$ are given by \cite{Bagchi:2015wna}
\be\label{ccftmode}
M=\frac{c_M}{24}-\sum_n e^{-in\varphi}M_n\,,\quad N=\frac{c_\mathcal L}{24}-\sum_ne^{-in\varphi}(\mathcal L_n-inuM_n)\,.
\ee
It is convenient to define $\mathcal L$ through
\be\label{rel:N-L}
N=\mathcal L+u\p_{\varphi}M\,,\quad \mathcal L=\frac{c_{\mathcal L}}{24}-\sum_{n}e^{-in\varphi}\mathcal L_n\,.
\ee
The modes $M_n,\mathcal L_n$ satisfy the following BMS$_3$ algebra
\be\ba\label{bms3}
[\mathcal L_m,\mathcal L_n]&=(m-n)\mathcal L_{m+n}+\frac{c_\mathcal L}{12}(m^3-m)\delta_{m,-n}\,,\\
[\mathcal L_m,M_n]&=(m-n)M_{m+n}+\frac{c_M}{12}(m^3-m)\delta_{m,-n}\,,\\
[M_m,M_n]&=0\,.
\ea
\ee
\eqref{ccftmode}  can be obtained from \eqref{cftmode}   through the UR limit. More precisely, we introduce the contraction parameter $\ell$ and let $\tau=iu/\ell$. Stress tensors $M$ and $N$ can be obtained through the following limits
\be\label{MN-limit}
M=-\lim_{\ell\to\infty}\frac{T+\bar T}{\ell}\,,\quad N=\lim_{\ell\to\infty}-(T-\bar T)
\ee
provided
\be\ba\label{URlimit}
c_M&=\lim_{\ell\to\infty}\frac{c+\bar c}{\ell}\,,\quad c_{\mathcal L}=\lim_{\ell\to\infty}(c-\bar c)\,,
\\M_n&=\lim_{\ell\to\infty}\frac{L_n+\bar L_{-n}}{\ell}\,,\quad \mathcal L_n=\lim_{\ell\to\infty}(L_n-\bar L_{-n})\,.
\ea
\ee
The algebra \eqref{bms3} can also be obtained by combining \eqref{vir} with \eqref{URlimit}. Now we consider the correlators of stress tensors in CCFT$_2$ in two different representations.

\paragraph{Highest weight representation}
The highest weight vacuum of the BMS$_3$ algebra is defined as
\be
M_n|0\rangle=\mathcal L_n|0\rangle=0\,,\quad n\geq-1\,.
\ee
In this representation,  the connected vacuum correlator between $M$ and $N$ is given by
\be\ba
\langle M(u_1,\varphi_1)N(u_2,\varphi_2)\rangle&=\sum_{n>1}\frac{c_M}{12}(n^3-n)e^{-in\varphi_{12}}\,.
\ea\ee
Letting $\varphi_{12}\to\varphi_{12}-i0^+$, the summation becomes
\be\label{cor-MN}
\langle M(u_1,\varphi_1)N(u_2,\varphi_2)\rangle=\frac{c_M}{32\sin^4\frac{\varphi_{12}-i0^+}{2}}\,.
\ee
Similarly, we have
\be
\ba\label{cor-NN}
\langle M(u_1,\varphi_1)M(u_2,\varphi_2)\rangle=0\,,\quad\langle N(u_1,\varphi_1)N(u_2,\varphi_2)\rangle=\frac{c_{\mathcal L}-2c_Mu_{12}\cot\frac{\varphi_{12}-i0^+}{2}}{32\sin^4\frac{\varphi_{12}-i0^+}{2}}\,.
\ea
\ee
It can be checked directly that the above correlators can be obtained as the UR limit of flipped correlators in CFT$_2$.
Note that the time dependent part of the $NN$ correlators is always fixed by the $MN$ correlator due to \eqref{rel:N-L}. More precisely, we have
\be
\langle N(u_1,\varphi_1)N(u_2,\varphi_2)\rangle=\langle\mathcal{L}(u_1,\varphi_1)\mathcal{L}(u_2,\varphi_2)\rangle+u_{12}\p_{\varphi_1}\langle M(u_1,\varphi_1)N(u_2,\varphi_2)\rangle\,.
\ee

\paragraph{Induced representation}
In the induced representation, the vacuum satisfies
\be\label{condition:induced}
\mathcal L_{\pm 1}|0\rangle_I=\mathcal L_0|0\rangle_I=M_n|0\rangle_I=0\,.
\ee
The condition \eqref{condition:induced} implies that the connected $MM$ correlator vanishes. It does not specify the action of the superrotation generators $\mathcal L_{|n|>1}$ on the state. Consequently, unlike in a highest weight representation, the remaining correlators cannot be derived solely from the algebra and the vacuum conditions written above. This ambiguity can be resolved within a specified microscopic model, but only after adding more structure. In free BMS scalar and fermion theories, the stress tensors are explicit composites of the elementary fields. Annihilation conditions for the matter modes can realize \eqref{condition:induced}, and the resulting matter correlators are spatially ultra-local. Once a normal-ordering prescription for the composite stress tensors is fixed, their correlators inherit the same spatial support \cite{Hao:2021urq,Hao:2022xhq}. These conditions on the matter modes supply additional information and are stronger than
the abstract vacuum condition \eqref{condition:induced}.

Since our aim is to isolate the model-independent information supplied by the parent CFT contraction, we do not choose a particular microscopic realization. We therefore return to the UR limit of ordinary highest weight CFT$_2$ stress tensor correlators. It is not difficult to show that
\be\ba\label{UR:ind}
\lim_{\ell\to\infty}\frac{\langle T_1T_2-\bar T_1\bar T_2\rangle_{HW}}{\ell}&=\lim_{\ell\to\infty}\left[\mathbb{F}\left(\frac{c-\bar c}{32\ell\sin^4\frac{\varphi_{12}}{2}}\right)-\frac{i\pi(c+\bar c)}{12\ell}(\p_{\varphi_1}^3+\p_{\varphi_1})\delta_{2\pi}(\varphi_{12})\right]\,,\\
\lim_{\ell\to\infty}\langle T_1T_2+\bar T_1\bar T_2\rangle_{HW}&=\lim_{\ell\to\infty}\left[\mathbb{F}\left(\frac{c+\bar c}{32\sin^4\frac{\varphi_{12}}{2}}\right)-\frac{i\pi(c-\bar c)}{12}(\p_{\varphi_1}^3+\p_{\varphi_1})\delta_{2\pi}(\varphi_{12})\right]\,,
\ea\ee
where $\mathbb F(f)$ is the finite part of the function $f$ in the sense of distributions. In our case, it is defined as
\be
\mathbb F\left(\frac{1}{\sin^4\frac{x}{2}}\right)=-\frac{4}{3}(\p_x^3+\p_x)\operatorname{PV}\left(\cot\frac{x}{2}\right)
\ee
with $\operatorname{PV}$ denoting the Cauchy principal value. By virtue of the limit \eqref{MN-limit}, the two limits in \eqref{UR:ind} should be viewed as $MN$ and $NN$ correlators respectively.
In order for \eqref{UR:ind} to be well defined, $c\pm \bar c$ need to be finite in the large $\ell$ limit. From \eqref{URlimit}, this implies that $c_M=0$ and $\langle MN\rangle=0$.  However, the finite part of $c+\bar c$ is   external data with respect to the CCFT$_2$ and enters  the $NN$ correlator. In other words, different parent CFTs can contract to the same BMS$_3$ algebra while producing different $NN$ correlators.
\section{Holographic computations of stress tensor correlators}\label{sec:geometric}
In this section, we discuss how various stress tensor correlators can be reproduced from the gravity side. 

\subsection{Phase space}
The metric of a locally AdS$_3$ spacetime with a flat cylindrical boundary in Bondi gauge is given by \cite{Compere:2015knw}
\be\label{phasespace}
ds^2=\left(-\frac{r^2}{\ell^2}+\mathcal M\right)du^2-2dudr+2\mathcal Ndud\varphi+r^2d\varphi^2\,,
\ee
where
\be\label{rel1}
\mathcal M=2(L(x^+)+ {\bar L}(x^-))\,,\quad \mathcal N=\ell(L(x^+)- {\bar L}(x^-))
\ee
with $x^\pm=u/\ell\pm\varphi$. At the classical level, the phase
space realizes two copies of the Virasoro algebra with Brown--Henneaux 
central charges \cite{Brown:1986nw}
\be\label{BH-central}
C=\bar C=\frac{3\ell}{2G}\,.
\ee
Here, we use $C,\bar C$ to denote the classical central charges and reserve $c,\bar c$ for the total central charges after
quantum corrections. 
Moreover,
$L,{\bar L}$ are related to CFT stress tensors $T,\bar T$ via
\be\label{CFT-convention}
T=\frac{C}{6}L\,,\quad \bar T=\frac{C}{6}{\bar L}\,.
\ee
The functions $L$ and $\bar L$ transform under boundary reparametrizations by the Virasoro coadjoint action.
At fixed central charge, a coadjoint orbit consists of all profiles
obtained from a given representative by this action
\cite{Witten:1987ty,Cotler:2018zff}.
We focus on orbits admitting constant representatives
$(L_0,\bar L_0)$.
Acting with the boundary reparametrizations $(f,\bar f)$ gives
\be\label{virorbit}
L(x^+)=f'^2L_0-\frac{1}{2}\{f,x^+\}\,,\quad  {\bar L}(x^-)=\bar f'^2\bar L_0-\frac{1}{2}\{\bar f,x^-\}\,,
\ee
where $\{f,x^+\}$ is the Schwarzian derivative. The asymptotically Flat$_3$ phase space can be obtained as the direct $\ell\to\infty$ limit of the Brown–Henneaux phase space \eqref{phasespace}.  We require $\mathcal{M}$ and $\mathcal{N}$  to be finite and denote their limits by $\mathcal{M}_{\text{flat}}$ and $\mathcal{N}_{\text{flat}}$. 
In the present convention, $\mathcal{M}_{\text{flat}},\mathcal{N}_{\text{flat}}$ are related to CCFT stress tensors $M,N$ introduced in the previous section via
\be\label{norm:MN}
\mathcal{M}_{\text{flat}}=-\frac{2}{k}M\,,\quad \mathcal{N}_{\text{flat}}=-\frac{1}{k}N\,,
\ee
with $k=\frac{1}{4G}$.
To take the flat limit of \eqref{virorbit}, we allow the
representatives and reparametrizations to depend on $\ell$.
Let $(\mathcal M_0,\mathcal L_0)$ denote the constant representative
of the limiting BMS$_3$ orbit, and let $h$ and $\alpha$ denote
the superrotation and supertranslation, respectively.
Following \cite{Merbis:2019wgk}, we regard $\alpha$ as a function
of $h$. At fixed $(u,\varphi)$, we impose
\be
\ba
{}&\lim_{\ell\to\infty}(L_0+\bar L_0)=\frac{\mathcal{M}_0}{2}\,,\quad \lim_{\ell\to\infty}\ell(L_0-\bar L_0)=\mathcal{L}_0\,,\\
{}&\lim_{\ell\to\infty}(f(x^+)-\bar f(x^-))=2h(\varphi)\,,\quad \lim_{\ell\to\infty}\ell(f(x^+)+\bar f(x^-))=2(\alpha(h(\varphi))+uh'(\varphi))\,.
\ea
\ee
A convenient smooth expansion realizing these limits is
\be\ba\label{limit:ads-flat}
L_0&=\frac{\mathcal{M}_0}{4}+\frac{\mathcal{L}_0}{2\ell}+O(\ell^{-2})\,,\quad\bar L_0=\frac{\mathcal{M}_0}{4}-\frac{\mathcal{L}_0}{2\ell}+O(\ell^{-2})\,,\\
f(x^+)&=h(x^+)+\frac{\alpha(h(x^+))}{\ell}+O(\ell^{-2})\,,\quad \bar f(x^-)=-h(-x^-)+\frac{\alpha(h(-x^-))}{\ell}+O(\ell^{-2})\,.
\ea\ee
Substituting these expansions into \eqref{rel1} and
\eqref{virorbit} gives
\be
\ba\label{bmsorbit}
\mathcal{M}_{\text{flat}}&=h'^2\mathcal{M}_0-2\{h,\varphi\}\,,\quad \mathcal N_{\text{flat}}=\mathcal L_{\text{flat}}+\frac{u}{2}\p_\varphi\mathcal M_{\text{flat}}\,,\\
\mathcal L_{\text{flat}}&=h'^2(\mathcal{L}_0+\mathcal{M}_0\p_h\alpha(h)-\p_h^3\alpha(h))\,.
\ea
\ee
Here $\mathcal L_{\mathrm{flat}}(\varphi)
=\mathcal N_{\mathrm{flat}}(0,\varphi)$ is the part of
$\mathcal N_{\mathrm{flat}}$ independent of $u$.
These expressions also follow directly from the BMS$_3$
coadjoint action \cite{Barnich:2014kra,Barnich:2015uva}.

\subsection{Holographic stress tensor correlators in CFT$_2$}
We restrict our discussion to Einstein gravity, for which  \eqref{BH-central} holds.
Using either  coadjoint orbit quantization or the Chern-Simons formulation, an orbit with constant representative $(L_0,\bar L_0)$ in the reduced phase space of pure AdS$_3$ gravity is described by the following action \cite{Witten:1987ty,Alekseev:1988ce,Cotler:2018zff}
\be
\ba\label{SAdS}
S_{AdS}=-\frac{C}{24\pi}\int dtd\varphi\left(\frac{f''\p_-f'}{f'^2}-\nu^2f'\p_-f\right)-\frac{C}{24\pi}\int dtd\varphi\left(\frac{\bar f''\p_+\bar f'}{\bar f'^2}-\bar\nu^2\bar f'\p_+\bar f\right)\,,
\ea
\ee
where $'$ denotes the derivative with respect to $\varphi$, $\p_\pm=\frac{1}{2}(\p_\varphi\pm\p_t)$ with $t=u/\ell$ and $(\nu^2,\bar\nu^2)=(-4L_0,-4\bar L_0)$. We restrict to real constant representatives satisfying
$
L_0\geq-\frac14,
\bar L_0\geq-\frac14,
$
for which the corresponding classical orbit Hamiltonians are bounded from
below. The equality $L_0=-1/4$, equivalently $\nu^2=1$, defines the
 vacuum orbit with stabilizer
$PSL(2,\mathbb R)$. The range $L_0>-1/4$ defines the normal orbits
with stabilizer $U(1)$, and similarly in the anti-holomorphic sector.
Using the field redefinition
\be\label{field-red-CFT}
F=\ln f'+i\nu f\,,\quad\bar F=\ln\bar f'+i\bar\nu\bar f\,,
\ee
the action becomes
\be\label{S-F}
S_{AdS}=-\frac{C}{24\pi}\int dtd\varphi\left[\p_-F F'+\p_+\bar F\bar F'\right]
\ee
up to total derivatives. As explained in \cite{Cotler:2018zff}, the action \eqref{S-F} describes a free theory for a generic normal orbit. As a consequence, it is straightforward to see that both the torus partition function and stress tensor correlators are one-loop exact  within this canonical free field model. A normal-orbit character only determines the combination $h-c/24$. The weight and total central charge will appear separately in the stress tensor correlator, which makes it a good observable to detect the quantum correction.

For the vacuum orbit, $PSL(2,\mathbb R)$ invariance fixes the vacuum weight, so the vacuum torus partition function suffices to determine the total central charges. 
The vacuum orbit must be treated separately because the $PSL(2,\mathbb R)$ quotient acts non-linearly on $F$. As a consequence, \eqref{S-F} cannot be treated as a free theory. 
Nevertheless, its torus partition function is shown to be  one-loop exact   and fixes the total central charges to  $(c,\bar c)=(C+13,C+13)$ \cite{Cotler:2018zff,Maloney:2007ud,Giombi:2008vd}. As we show in appendix \ref{appB}, the reversed barred regime defines an opposite polarization compatible with the lowest weight character and leads to a shift $-13$ of $\bar c$.

Plugging \eqref{field-red-CFT} into \eqref{virorbit} and using \eqref{CFT-convention}, we have
\be
T=-\frac{C}{12}\left(F''-\frac{F'^2}{2}\right)\,,\quad\bar T=-\frac{C}{12}\left(\bar F''-\frac{\bar F'^2}{2}\right)\,.
\ee
Expanding $F,\bar F$ around their saddles
\be
F=i\nu\varphi+\epsilon\,,\quad\bar F=i\bar\nu\varphi+\bar\epsilon\,,
\ee
the quadratic action becomes
\be\label{SAdS-L}
S_{AdS}=-\frac{C}{24\pi}\int dtd\varphi(\p_-\epsilon\epsilon'+\p_+\bar\epsilon\bar\epsilon')\,,
\ee
and the stress tensors are\footnote{
The finite additive constants needed to match the cylinder convention
of section~\ref{sec:boundary} arise from normal ordering.
We leave them implicit throughout this section because they do not
affect the connected correlators considered here.
The same applies to the BMS$_3$ calculation below.
}
\be\ba\label{T-epsilon}
T&=-\frac{C\nu^2}{24}+\frac{C(i\nu\epsilon'-\epsilon'')}{12}+\frac{  C}{24}:\epsilon'^2:\,,\\
\bar T&=-\frac{C\bar\nu^2}{24}+\frac{C(i\bar\nu\bar\epsilon'-\bar\epsilon'')}{12}+\frac{C}{24}:\bar\epsilon'^2:\,,
\ea
\ee
where the colons denote normal ordering in the selected polarization.  
To compute the correlator, we can work in the Euclidean signature by letting $t=-i\tau$. The Euclidean action becomes \footnote{The sign of the Euclidean action is fixed by the convention $S_E=-iS_L$.}
\be\label{SAdS-Eu}
S_{AdS}^{\text{E}}=\frac{C}{24\pi}\int d\tau d\varphi(\bar\p\epsilon\epsilon'+\p\bar\epsilon\bar\epsilon')\,,
\ee
where $\p=\frac{1}{2}(\p_{\varphi}+i\p_\tau),\bar\p=\frac{1}{2}(\p_{\varphi}-i\p_\tau)$. Letting
\be
\epsilon=\int dw\sum_{n\neq0}e^{-iw\tau-in\varphi}\epsilon_{n}(w)\,,\quad \bar\epsilon=\int dw\sum_{n\neq0}e^{-iw\tau-in\varphi}\bar\epsilon_{n}(w)\,,
\ee
the action becomes
\be\ba
S_{AdS}^{\text{E}}=&\frac{C}{48\pi}\int d\tau d\varphi\int dw_1dw_2\sum_{n_1n_2\neq0}e^{-i(w_1+w_2)\tau-i(n_1+n_2)\varphi}\\
&\times\left[i(in_1+w_1)n_2\epsilon_{n_1}(w_1)\epsilon_{n_2}(w_2)+i(in_1-w_1)n_2\bar\epsilon_{n_1}(w_1)\bar\epsilon_{n_2}(w_2)\right]
\\=&\frac{\pi C}{12}\int dw\sum_n[(n-iw)n\epsilon_n(w)\epsilon_{-n}(-w)+(n+iw)n\bar\epsilon_{n}(w)\bar\epsilon_{-n}(-w)]\,.
\ea
\ee
Therefore, we have
\be\label{ee-momentum}
\langle\epsilon_{n_1}(w_1)\epsilon_{n_2}(w_2)\rangle=\frac{6\delta_{n_1,-n_2}\delta(w_1+w_2)}{\pi Cn_1(n_1-iw_1)}\,,\quad \langle\bar\epsilon_{n_1}(w_1)\bar\epsilon_{n_2}(w_2)\rangle=\frac{6\delta_{n_1,-n_2}\delta(w_1+w_2)}{\pi Cn_1(n_1+iw_1)}\,.
\ee
Performing a Fourier transformation of \eqref{ee-momentum} gives 
\be\ba\label{cor-ee}
\langle \epsilon(\tau_1,\varphi_1)\epsilon(\tau_2,\varphi_2)\rangle_E&=-\frac{12}{C}\ln(1-e^{-\text{sign}(\tau_{12})(\tau_{12}+i\varphi_{12})})\,,\\
\langle\bar\epsilon(\tau_1,\varphi_1)\bar\epsilon(\tau_2,\varphi_2)\rangle_E&=-\frac{12}{C}\ln(1-e^{\text{sign}(-\tau_{12})(\tau_{12}-i\varphi_{12})})\,.
\ea
\ee
The appearance of the sign function suggests that the path integral inverse of the Euclidean quadratic kernel gives the time-ordered correlator, i.e.
\be
\langle\epsilon(\tau_1,\varphi_1)\epsilon(\tau_2,\varphi_2)\rangle_E=\theta(\tau_{12})\langle\epsilon(\tau_1,\varphi_1)\epsilon(\tau_2,\varphi_2)\rangle+\theta(\tau_{21})\langle\epsilon(\tau_2,\varphi_2)\epsilon(\tau_1,\varphi_1)\rangle
\ee
with
\be\label{ee-Eu}
\langle\epsilon(\tau_1,\varphi_1)\epsilon(\tau_2,\varphi_2)\rangle=-\frac{12}{C}\ln(1-e^{-\tau_{12}-i\varphi_{12}})\,,\quad \langle\bar\epsilon(\tau_1,\varphi_1)\bar\epsilon(\tau_2,\varphi_2)\rangle=-\frac{12}{C}\ln(1-e^{-\tau_{12}+i\varphi_{12}})
\ee
for $\tau_{12}>0$.
Then we can compute the connected Euclidean correlators between stress tensors and get
\be\ba\label{TT-orbit-E}
\langle T(\tau_1,\varphi_1)T(\tau_2,\varphi_2)\rangle&=\frac{C^2}{144}\langle(i\nu\epsilon'-\epsilon'')_1(i\nu\epsilon'-\epsilon'')_2\rangle+\frac{C^2}{576}\langle:\epsilon'^2_1::\epsilon'^2_2:\rangle
\\&=\frac{C+1}{32\sinh^4\frac{\tau_{12}+i\varphi_{12}}{2}}+\frac{C(1-\nu^2)}{48\sinh^2\frac{\tau_{12}+i\varphi_{12}}{2}}\,.
\ea
\ee
This can be compared with the stress tensor correlator in the primary state derived in appendix \ref{app:A}. We find \eqref{TT-orbit-E} agrees with the highest weight correlator \eqref{TT-h-HW} provided 
$
h_\nu=\frac{C(1-\nu^2)}{24}$ and $c=C+1$.
The barred sector gives the analogous result.

As discussed in the previous section, the ordinary real Euclidean
slice does not provide a common convergence domain for the
holomorphic highest weight sector and the anti-holomorphic flipped
sector. A flipped correlator may be defined on a suitable contour in
the complexified Euclidean cylinder, but it is more direct to work
canonically in Lorentzian signature, where, as we will see, the two representations
correspond to different choices of reference state or, equivalently, pole prescriptions.
In the following, we describe another way to compute the correlators in Lorentzian signature. 
We now quantize \eqref{SAdS-L} as a first-order phase-space system.  Rewriting \eqref{SAdS-L} as
\be
S_{AdS}=\frac{C}{48\pi}\int dtd\varphi(\dot{\epsilon}\epsilon'-\dot{\bar\epsilon}\bar\epsilon'-\epsilon'^2-\bar\epsilon'^2)\,,
\ee
and using the expansion
\be
\epsilon=\sum_{n\neq0}\epsilon_n(t)e^{-in\varphi}\,,\quad\bar\epsilon=\sum_{n\neq0}\bar\epsilon_n(t)e^{-in\varphi}\,,
\ee
the action can be written in the following form
\be
S_{AdS}=\int dt (L_{kin}-H)\,,
\ee
where the kinetic part and the Hamiltonian are given by
\be\ba
L_{kin}&=\frac{iC}{24}\sum_{n\neq0} n(\dot\epsilon_n\epsilon_{-n}-\dot{\bar\epsilon}_n\bar\epsilon_{-n})\,,\\
H&=\frac{C}{24}\sum_{n\neq0}n^2(\epsilon_n\epsilon_{-n}+\bar\epsilon_n\bar\epsilon_{-n})\,.
\ea
\ee
From the kinetic term, we can obtain the equal-time commutator
\be
[\epsilon_n(t),\epsilon_{-m}(t)]=\frac{12}{Cn}\delta_{nm}\,,\quad [\bar\epsilon_n(t),\bar\epsilon_{-m}(t)]=-\frac{12}{Cn}\delta_{nm}\,.
\ee
Using the Hamilton equations
\be
\dot\epsilon_n(t)=i[H,\epsilon_n(t)]=-in\epsilon_n(t)\,,\quad \dot{\bar\epsilon}_n(t)=i[H,\bar\epsilon_n(t)]=in\bar\epsilon_n(t)\,,
\ee
we have
\be\ba\label{exp-epsilon}
\epsilon(t,\varphi)&=\sum_{n>0}\big[\epsilon_ne^{-in(t+\varphi)}+\epsilon_{-n}e^{in(t+\varphi)}\big]\,,\\
\bar\epsilon(t,\varphi)&=\sum_{n>0}\big[\bar\epsilon_ne^{in(t-\varphi)}+\bar\epsilon_{-n}e^{-in(t-\varphi)}\big]\,.
\ea
\ee
If we define the orbit ground state $|\nu\rangle$ via
\be\label{HW-ground}
\epsilon_n|\nu\rangle=\bar\epsilon_{-n}|\nu\rangle=0\,,\quad n>0\,,
\ee
then we can compute the   correlators in this orbit ground state as follows
\be\ba\label{ee-Lorentz}
\langle\epsilon(t_1,\varphi_1)\epsilon(t_2,\varphi_2)\rangle&=\sum_{n>0}\frac{12}{Cn}e^{-in(t_{12}+\varphi_{12})}=-\frac{12}{C}\ln(1-e^{-i(t_{12}+\varphi_{12}-i0^+)})\,,\\
\langle\bar\epsilon(t_1,\varphi_1)\bar\epsilon(t_2,\varphi_2)\rangle&=\sum_{n>0}\frac{12}{Cn}e^{-in(t_{12}-\varphi_{12})}=-\frac{12}{C}\ln(1-e^{-i(t_{12}-\varphi_{12}-i0^+)})\,,
\ea
\ee
where we have added an $i0^+$ term to make the summation converge via the analytic continuation $t_{12}\to t_{12}-i0^+$. \eqref{ee-Lorentz} agrees with the analytic continuation of \eqref{ee-Eu} by setting $\tau_{12}=0^++it_{12}$. The state $|\nu\rangle$ defined in \eqref{HW-ground} is not the vacuum state considered in section 2. Since the state is annihilated by certain fluctuation modes around the normal coadjoint orbit, it should be regarded as a primary state, as we have already seen from the Euclidean stress tensor correlators.

According to the discussion in the previous section, it is the flipped vacuum that is closely related to the highest weight vacuum in CCFT. Here, we may also consider defining the non-unitary flipped  reference state as 
\be\label{flip-nu}
\epsilon_n|\nu\rangle_F=\bar\epsilon_n|\nu\rangle_F=0\,,\quad n>0\,.
\ee
The correlator between two $\epsilon$ fields remains the same, while the  $\bar\epsilon$ correlator changes to
\be\ba\label{ee-Flip}
\langle\bar\epsilon(t_1,\varphi_1)\bar\epsilon(t_2,\varphi_2)\rangle_F=-\sum_{n>0}\frac{12}{Cn}e^{in(t_{12}-\varphi_{12})}=\frac{12}{C}\ln(1-e^{i(t_{12}-\varphi_{12}+i0^+)})\,.
\ea
\ee
Using \eqref{ee-Flip}, we obtain the connected correlator of $\bar T$ in the flipped representation
\be\ba\label{TT-h-Flip}
\langle\bar T(t_1,\varphi_1)\bar T(t_2,\varphi_2)\rangle_F&=\frac{C^2}{144}\langle(i\bar\nu\bar\epsilon'-\bar\epsilon'')_1(i\bar\nu\bar\epsilon'-\bar\epsilon'')_2\rangle_F+\frac{C^2}{576}\langle:\bar\epsilon'^2_1::\bar\epsilon'^2_2:\rangle
\\&=-\frac{C-1}{32\sin^4\frac{t_{12}-\varphi_{12}+i0^+}{2}}+\frac{C(1-\bar\nu^2)}{48\sin^2\frac{t_{12}-\varphi_{12}+i0^+}{2}}\,,
\ea
\ee
Comparing with the barred version of \eqref{TT-h-F} under the continuation $\bar w_{12}=i(t_{12}-\varphi_{12})-0^+$, it is easy to find that \eqref{TT-h-Flip} is the stress tensor correlator in the primary state $|\bar h_{\bar\nu}\rangle$, with $\bar h_{\bar\nu}=\frac{C(1-\bar\nu^2)}{24}$,
in the flipped representation, where the central charge is shifted by $-1$ at the quantum level.

We pause to briefly summarize. On the ordinary real Euclidean slice, the geometric action gives the correlators in the highest weight representation.  If we instead work with the Lorentzian action and use a first-order approach, the evolution of boundary gravitons can be studied. More importantly, the non-unitary flipped reference state can be defined via a choice of polarization opposite to the unitary one. By computing the stress tensor correlators, the unitary and non-unitary states are identified with primary states in the highest weight and flipped representations respectively.  Besides,
the result also suggests that for a normal orbit, the central charge receives quantum corrections $(c,\bar c)=(C+1,C+1)$ in the highest weight representation and $(c,\bar c)=(C+1,C-1)$ in the flipped representation. If we apply the contraction relation \eqref{URlimit} in the flipped representation, this implies that $c_M=\frac{3}{G}$ receives no quantum correction while $c_{\mathcal L}=2$. This is consistent with the result of a normal orbit in Flat$_3$ gravity \cite{Merbis:2019wgk}.  As we stressed before, the correlators for the vacuum orbit cannot be obtained by simply setting $\nu^2=1$ or $\bar\nu^2=1$ due to the nonlinearity of the $PSL(2,\mathbb R)$ quotient. 
Instead, we can study the torus partition function, which suggests that $(c,\bar c)=(C+13,C+13)$ for the highest weight representation and $(c,\bar c)=(C+13,C-13)$ for the flipped representation. 
See appendix \ref{appB} for details.

\paragraph{Quantum corrected Virasoro algebra}
The shift of the central charges can also be obtained by studying the quantum corrected Virasoro algebra in different representations. 
The commutators $[L_n,L_m]$ and $[\bar L_n,\bar L_m]$ for different choices of  state can be computed directly. We shall focus on the barred sector, because this is precisely where the polarization prescription leads to different results.
Plugging \eqref{exp-epsilon} into \eqref{T-epsilon} and letting
\be
\bar T+\frac{ C\bar\nu^2}{24}=\sum_n\bar L^{\bar\nu}_ne^{-inx^-}\,,
\ee
we get
\be
\bar L^{\bar\nu}_n=\frac{C}{12}(n^2-\bar\nu n)\eta_n-\frac{C}{24}\sum_pp(n-p):\eta_p\eta_{n-p}:\,,
\ee
where $\eta_n=\bar\epsilon_{-n}$ and the normal ordering puts the annihilation operators to the right. We can already see that the dependence on the representation lies in the normal ordering, which is key to giving different quantum corrections to the central charge. Define
\be
A_n=\frac{C}{12}(n^2-\bar\nu n)\,,\quad B_n=-\frac{C}{24}\sum_pp(n-p):\eta_p\eta_{n-p}:\,.
\ee
Since two normal orderings differ by a $c$-number, $[B_n,\eta_m]$ is independent of the choice of representation.
Using $[\eta_n,\eta_m]=\frac{12}{Cn}\delta_{n+m,0}$, we have
\be\ba
[B_n,\eta_m]&=-\frac{C}{24}\sum_pp(n-p)[\eta_p\eta_{n-p},\eta_m]
=-(n+m)\eta_{n+m}\,.
\ea
\ee
To compute $[B_n,B_m]$, we note that
\be\ba
[[B_n,B_m],\eta_r]&=[B_n,[B_m,\eta_r]]-[B_m,[B_n,\eta_r]]
\\&=(m-n)(n+m+r)\eta_{n+m+r}\\
&=(n-m)[B_{n+m},\eta_r]\,.
\ea\ee
Therefore, $[B_n,B_m]-(n-m)B_{n+m}$ commutes with all $\eta_r$ and is central.
Consequently, we have
\be
[B_n,B_m]=(n-m)B_{n+m}+C_{n,m}\,.
\ee
By considering $\langle \nu|[B_n,B_m]|\nu\rangle$, we have $C_{n,m}=C_n\delta_{n,-m}$. In the highest weight representation and assuming $n>0$, we have
\be
C_n=\langle \nu|B_nB_{-n}|\nu\rangle=\frac{1}{2}\sum_{p=1}^{n-1}p(n-p)=\frac{n^3-n}{12}\,.
\ee
For the flipped representation, the central term can be obtained by simply flipping the sign of $n$ so that $C_n=-\frac{n^3-n}{12}$. Finally, we get
\be\ba
[\bar L^{\bar\nu}_n,\bar L^{\bar\nu}_m]&=\frac{12}{Cn}A_nA_m\delta_{n+m,0}+(n+m)(A_n-A_m)\eta_{n+m}+(n-m)B_{n+m}+C_n\delta_{n+m,0}
\\&=(n-m)\bar L_{n+m}^{\bar\nu}+\frac{Cn(n^2-\bar\nu^2)+12C_n}{12}\delta_{n+m,0}\,.
\ea
\ee
With the shift $\bar L_n^{\bar\nu}=\bar L_n-\frac{C(1-\bar\nu^2)}{24}\delta_{n,0}$, we can recover the standard Virasoro algebra with central charge $\bar c=C+1$ for the highest weight representation and $\bar c=C-1$ for the flipped representation, which agrees with our previous calculation.

\paragraph{Pole prescription in Lorentzian signature} 
In Lorentzian signature, the inverse of the quadratic kernel of $S_{AdS}$ contains the factor $(n+{w})^{-1}$ in frequency space for the barred sector. To make the Fourier transformation well defined, we need to choose an integration contour or a pole prescription. The difference between two representations can also be understood as a different choice of pole prescription. 
 To see this, we consider the Feynman propagator. In the highest weight representation, we have
\be\ba
\langle \mathcal T\bar\epsilon(t_1,\varphi_1)\bar\epsilon(t_2,\varphi_2)\rangle&=\sum_{n>0}\frac{12}{Cn}\left[\theta(t_{12})e^{-in(t_{12}-\varphi_{12})}+\theta(t_{21})e^{in(t_{12}-\varphi_{12})}\right]
\\&=\sum_{n\neq0}\int\frac{dw}{2\pi}e^{-iwt_{12}-in\varphi_{12}}\left[-\frac{12i}{Cn}\frac{1}{w+n-i\text{sign}(n)0^+}\right]\,,
\ea
\ee
where $\mathcal{T}$ denotes the Lorentzian time-ordering.
In the flipped representation, we have
\be\ba
\langle\mathcal T\bar\epsilon(t_1,\varphi_1)\bar\epsilon(t_2,\varphi_2)\rangle_F&=-\sum_{n>0}\frac{12}{Cn}\left[\theta(t_{12})e^{in(t_{12}-\varphi_{12})}+\theta(t_{21})e^{-in(t_{12}-\varphi_{12})}\right]
\\&=\sum_{n\neq0}\int\frac{dw}{2\pi}e^{-iwt_{12}-in\varphi_{12}}\left[-\frac{12i}{Cn}\frac{1}{w+n+i\text{sign}(n)0^+}\right]\,.
\ea
\ee
It is easy to see that the Feynman propagators in the two representations differ only by the sign of $i0^+$ in the denominator. 

To summarize, the inverse of the Euclidean quadratic kernel is unambiguously defined and gives rise to the Euclidean correlator that fits the highest weight representation. However, when we work in the Lorentzian signature, where left moving and right moving parts are independent, a pole prescription needs to be specified in order to make sense of the inverse of the quadratic kernel. Correlators in both highest weight and flipped representations can be obtained provided that a pole prescription is supplied as additional state data.

\subsection{Holographic stress tensor correlators in CCFT$_2$}
We now consider the BMS$_3$ geometric action which is given by \cite{Merbis:2019wgk} \footnote{We choose the convention such that $Z\sim e^{iS_{\text{flat}}}=e^{-S_{\text{flat}}^{\text{E}}}$, so our action differs by an overall minus sign from \cite{Merbis:2019wgk}.}
\be
\ba\label{Sgeo-flat}
S_{\text{flat}}=\frac{k}{2\pi}\int dud\varphi\left((\mathcal{L}_0+\mathcal{M}_0\p_h\alpha(h)-\p_h^3\alpha(h))(\dot h-\mu_Lh')h'-\frac{\mu_M}{2}({\mathcal M_0}h'^2-2\{h,\varphi\})\right)\,,
\ea
\ee
where a dot and a prime denote $\p_u$ and $\p_{\varphi}$, respectively.
The constants $\mu_L$ and $\mu_M$ specify the orbit Hamiltonian. The choice $\mu_L=0,\mu_M=1$ gives the Hamiltonian suggested by the Chern-Simons formulation and $u$ becomes the physical Bondi time. The classification of BMS$_3$ orbits in terms of their constant representatives $(\mathcal{M}_0,\mathcal{L}_0)$ is reviewed in \cite{Merbis:2019wgk}. We restrict our attention to orbits whose Hamiltonian under the physical choice $\mu_L=0,\mu_M=1$ is bounded from below. These include the massive BMS$_3$ orbits with $\mathcal{M}_0>-1$, as well as the vacuum orbit with $(\mathcal{M}_0,\mathcal{L}_0)=(-1,0)$.
Before proceeding, it is worth explaining that when we write down the action \eqref{Sgeo-flat}, $h$ and $\alpha$ are functions of both $u$ and $\varphi$, and describe a time-dependent path on the coadjoint orbit.
When promoted to an operator, $\alpha$ will evolve in time linearly as we will see later. The second equation in \eqref{bmsorbit} originates from the Einstein equation $\p_u\mathcal{N}_{\text{flat}}=\frac{1}{2}\p_{\varphi}\mathcal{M}_{\text{flat}}$, which should be obeyed under time evolution. Therefore, $\mathcal L_{\rm flat}$ should be understood as the time independent integration constant. As a result, the right hand side of the last equation in \eqref{bmsorbit} should be evaluated at $u=0$. This is important for us to derive the correlators consistent with field theory.

If we define fields $\Phi$ and $\Theta$ by \footnote{This field redefinition is written for $\mathcal M_0\ne0$.
The final correlators at $\mathcal M_0=0$ are obtained by continuity.}
\be
\Phi=-\ln\left(e^{-\sqrt{\mathcal{M}_0}h}\right)'\,,\quad\Theta=\frac{\mathcal{L}_0h}{\sqrt{\mathcal{M}_0}}+\sqrt{\mathcal{M}_0}\alpha-\frac{\alpha'}{h'}\,,
\ee
the action can be rewritten, up to total derivative terms, as
\be\label{Sflat}
S_{\text{flat}}=\frac{k}{2\pi}\int dud\varphi\left(\dot\Theta\Phi'-\frac{\mu_M}{2}\Phi'^2-\mu_L\Theta'\Phi'\right)\,.
\ee
The stress tensors become
\be
\mathcal{M}_{\text{flat}}=2\Phi''+:\Phi'^2:\,,\quad \mathcal{L}_{\text{flat}}=:\Phi'\Theta':+\Theta''\big|_{u=0}\,.
\ee
As we have done before, we can compute correlators between fluctuating modes using two approaches. 
The first approach starts with the Euclidean action obtained by a Wick rotation and the correlators between different fields can be obtained by the inverse of the Euclidean quadratic kernel. In this approach, it can be seen that nonzero $\mu_L$ changes ${w}^{-1}$ to $({w}+i\mu_Ln)^{-1}$ in momentum space, moving the poles off the real frequency contour. To match with the field theory side, the choice $\mu_L=0,\mu_M=1$ is made eventually \cite{Merbis:2019wgk}. Here, we take the second approach by treating \eqref{Sflat} as a first-order system. The advantage of this approach is that we can make the physical choice $\mu_L=0,\mu_M=1$ at the beginning.
We expand $\Phi$ and $\Theta$ around their saddles as
\be
\Phi=\sqrt{\mathcal{M}_0}\varphi+\varepsilon\,,\quad \Theta=\frac{\mathcal{L}_0}{\sqrt{\mathcal{M}_0}}\varphi+\zeta\,,
\ee
so that
\be\label{ML-ez}
\mathcal{M}_{\text{flat}}=\mathcal{M}_0+2\sqrt{\mathcal{M}_0}\varepsilon'+2\varepsilon''+:\varepsilon'^2:\,,\quad \mathcal{L}_{\text{flat}}=\mathcal{L}_0+\sqrt{\mathcal{M}_0}\zeta'+\frac{\mathcal{L}_0}{\sqrt{\mathcal{M}_0}}\varepsilon'+\zeta''+:\varepsilon'\zeta':\big|_{u=0}\,,
\ee
The quadratic action of fluctuations is then given by
\be\label{bms-act}
S_{\text{flat}}=\frac{k}{2\pi}\int dud\varphi\left(\dot\zeta\varepsilon'-\frac{1}{2}\varepsilon'^2\right)\,.
\ee
Using the mode expansion
\be\label{mode-ez}
\varepsilon(u,\varphi)=\sum_{n\neq0}\varepsilon_n(u)e^{-in\varphi}\,,\quad \zeta(u,\varphi)=\sum_{n\neq0}\zeta_n(u)e^{-in\varphi}\,,
\ee
the action becomes
\be
S_{\text{flat}}=k\int du\sum_{n\neq0}\left[in\dot\zeta_n\varepsilon_{-n}-\frac{1}{2}n^2\varepsilon_n\varepsilon_{-n}\right]\,.
\ee
The kinetic term implies the equal-time commutator
\be
[\zeta_n,\varepsilon_{-m}]=\frac{1}{kn}\delta_{nm}\,.
\ee
The Hamiltonian is
\be
H_{\text{flat}}= \sum_{n\neq0}\frac{k}{2}n^2\varepsilon_n\varepsilon_{-n}\,.
\ee
As a result, Heisenberg equations give the following evolution equations
\be\ba
\dot\varepsilon_n&=i[H_{\text{flat}},\varepsilon_n]=0\,,\quad
\dot\zeta_n=i[H_{\text{flat}},\zeta_n]=-in\varepsilon_n\,,
\ea
\ee
whose solutions are given by
\be\label{e-zeta}
\varepsilon_n(u)=\varepsilon_n(0)\,,\quad \zeta_n(u)=\zeta_n(0)-inu\varepsilon_n(0)\,.
\ee
If we choose the highest weight-like reference state which satisfies
\be
\varepsilon_n|\mathcal{L}_0,\mathcal{M}_0\rangle=\zeta_n|\mathcal{L}_0,\mathcal{M}_0\rangle=0\,,\quad n>0\,,
\ee
then the Wightman correlators are
\be\ba\label{bms-cor-L}
\langle\varepsilon(u_1,\varphi_1)\varepsilon(u_2,\varphi_2)\rangle&=0\,,\\
\langle\varepsilon(u_1,\varphi_1)\zeta(u_2,\varphi_2)\rangle&=\sum_{n>0}\frac{e^{-in\varphi_{12}}}{kn}=-\frac{1}{k}\ln(1-e^{-i(\varphi_{12}-i0^+)})
\,,\\
\langle\zeta(u_1,\varphi_1)\zeta(u_2,\varphi_2)\rangle&=\frac{i u_{12}}{k(1-e^{i(\varphi_{12}-i0^+)})}\,,
\ea\ee
where we have used $\varphi_{12}\to\varphi_{12}-i0^+$ to make the summation convergent. 
Having obtained \eqref{bms-cor-L}, we can compute the connected correlators of stress tensors and find
\be
\ba\label{cor:flat3}
\langle\mathcal{M}_{\text{flat}}(u_1,\varphi_1)\mathcal{M}_{\text{flat}}(u_2,\varphi_2)\rangle&=0\,,\\
\langle\mathcal{M}_{\text{flat}}(u_1,\varphi_1)\mathcal{L}_{\text{flat}}(u_2,\varphi_2)\rangle&=\frac{3}{4k\sin^4\frac{\varphi_{12}-i0^+}{2}}-\frac{(\mathcal{M}_0+1)}{2k\sin^2\frac{\varphi_{12}-i0^+}{2}}\,,\\
\langle\mathcal{L}_{\text{flat}}(u_1,\varphi_1)\mathcal{L}_{\text{flat}}(u_2,\varphi_2)\rangle&=\frac{1}{16k^2\sin^4\frac{\varphi_{12}-i0^+}{2}}-\frac{\mathcal{L}_0}{2k\sin^2\frac{\varphi_{12}-i0^+}{2}}\,.
\ea
\ee
Taking into account the normalization \eqref{norm:MN}, we compare \eqref{cor:flat3} with \eqref{cor:CCFT-primary}. For a generic massive orbit with $\mathcal{M}_0>-1$, the result agrees with the stress tensor correlators of a CCFT$_2$ in the primary state $|\Delta,\xi\rangle$. The corresponding weights and central charges are
\be
\Delta=k\mathcal{L}_0\,,\quad
\xi=\frac{k}{2}(\mathcal{M}_0+1)\,,\quad
c_M=\frac{3}{G}\,,\quad
c_{\mathcal{L}}=2\,.
\ee
As in the Virasoro case, however, \eqref{bms-act} is not genuinely free on the vacuum orbit with $(\mathcal{M}_0,\mathcal{L}_0)=(-1,0)$, because the stabilizer group $ISL(2,\mathbb{R})$ acts nonlinearly. For this orbit, the central charges including quantum corrections are
\be
c_M^{\mathrm{vac}}=\frac{3}{G}\,,\quad
c_{\mathcal{L}}^{\mathrm{vac}}=26
\ee
in the highest weight representation. These values follow from the one-loop exact torus partition function computed in \cite{Merbis:2019wgk,Cotler:2024cia,Simon:2024dwm}. They can also be obtained by taking the UR limit \eqref{URlimit} of the parent central charges
\be
(c,\bar c)=\left(\frac{3\ell}{2G}+13,\frac{3\ell}{2G}-13\right)
\ee
 in the flipped representation.

\section{Holographic renormalization}\label{sec:hren}
In this section, we first study the variational principle of three dimensional Einstein gravity with negative cosmological constant in Bondi gauge.
After adding appropriate boundary actions, the variation of the action is compatible with Dirichlet boundary conditions, which allows us to identify boundary sources and their dual operators. Bondi gauge  makes the flat limit straightforward. At the end of this section, we also comment on the variational principle of the  theory of flat gravity coupled to a massless scalar field.
\subsection{Pure AdS$_3$}
The bulk action for pure AdS$_3$ gravity is given by
\be
S_{\text{bulk}}=\frac{1}{16\pi G}\int d^3x\sqrt{-g}(R+2\Lambda)
\ee
with $\Lambda=\ell^{-2}$. 
We write the metric in the following form
\be\label{generalmet}
ds^2=g_{MN}dx^Mdx^N=h_{\mu\nu} dx^\mu dx^\nu+h_{r\mu} drdx^\mu\,,
\ee
where bulk indices $M,N$ run over $(r,u,\varphi)$, while $\mu,\nu$ run over $(u,\varphi)$.
Metric components in \eqref{generalmet} are expanded in the following way
\be\label{expand-h}
h_{\mu\nu}=r^2h_{\mu\nu}^{(-2)}+rh_{\mu\nu}^{(-1)}+h_{\mu\nu}^{(0)}\,,\quad h_{r\mu}=-2\tau_\mu+r^{-1}h_{r\mu}^{(1)}+r^{-2}h_{r\mu}^{(2)}\,.
\ee
The expansion is complete for the solutions of pure Einstein gravity considered here. The equations of motion are
\be
E_{MN}=R_{MN}-\frac{1}{2}g_{MN}\left(R+2\Lambda\right)=0\,.
\ee
Solving $E_{r\mu}=0$ at order $r^0$ implies that $h_{\mu\nu}^{(-2)}+\Lambda\tau_\mu\tau_\nu$ is degenerate. Therefore, we can parametrize $h_{\mu\nu}^{(-2)}$ as follows
\be
h_{\mu\nu}^{(-2)}=e_\mu e_\nu-\Lambda\tau_\mu\tau_\nu\,.
\ee
Using $e_\mu,\tau_\mu$, we can define $e^\mu, v^\mu$ via
\be\label{def-ev}
e^\mu e_\mu=-v^\mu\tau_\mu=1\,,\quad e^\mu\tau_\mu=v^\mu e_\mu=0\,.
\ee
We use $e\equiv\tau_ue_\varphi-\tau_\varphi e_u$, and let $\mathcal{L}_v,\mathcal{L}_e$ denote  Lie derivatives along $v^\mu,e^\mu$ respectively.
The following gauge conditions are imposed while solving the remaining Einstein equations
\be\label{gauge}
e^\mu h_{r\mu}=0\,,\quad e^\mu e^\nu h_{\mu\nu}=r^2\,.
\ee
With such a gauge, solving $E_{rr}=0$ at order $r^{-3}$ and $E_{r\mu}=0$ at order $r^{-1}$ gives
\be
v^\mu h^{(1)}_{r\mu}=0\,,\quad v^\mu v^\nu h^{(-1)}_{\mu\nu}=-2K\,,\quad   e^\mu v^\nu h^{(-1)}_{\mu\nu}=K_\tau\,,
\ee
where $K\equiv-e^\mu\mathcal{L}_ve_\mu,K_\tau\equiv e^\mu\mathcal{L}_v\tau_\mu$. Solving  $E_{r\mu}=0$ at order $r^{-3}$ and $E_{rr}=0$ at order $r^{-5}$ under the gauge choice gives $h_{r\mu}^{(2)}=0$. In the end,
solving $v^\mu v^\nu E_{\mu\nu}=  e^\mu v^\nu E_{\mu\nu}=0$ at order $r^{-1}$ gives
\be\ba\label{Ward:AdS}
\mathcal{W}_1\equiv& \left(\frac{1}{2}\mathcal{L}_v-K\right)(M_0+K_\tau^2+2\mathcal{L}_{  e}K_\tau)
+\mathcal{L}_{  e}(\mathcal{L}_{  e}K+2KK_\tau)\\
&-K(\mathcal{L}_{  e}K_\tau-K_\tau^2)
-\Lambda(\mathcal{L}_{  e}+2K_\tau)N_0=0\,,\\
\mathcal{W}_2\equiv&(\mathcal{L}_v-2K)N_0-\frac{1}{2}(\mathcal{L}_{ e}+2K_\tau)M_0=0\,,
\ea\ee
where 
\be
 M_0=v^\mu v^\nu h_{\mu\nu}^{(0)}\,,\quad N_0=v^\mu e^\nu h_{\mu\nu}^{(0)}\,.
\ee 
 It can  be shown that the remaining Einstein equations are solved provided \eqref{Ward:AdS} is satisfied. 
 A well-defined Dirichlet variational principle requires boundary terms. Counterterms for a generic boundary have been studied in \cite{Parattu:2016trq} and the result is applied to flat gravity in \cite{Hartong:2025jpp}. For pure AdS$_3$ gravity, boundary actions are found to be
\be
\ba
S_{\text{ext}}&=\frac{1}{8\pi G}\int d^2x\sqrt{-g}\left(    \delta^M_P+V^MN_P\right)\nabla_MN^P\,,
\\\tilde S_{\text{ext}}&=-\frac{1}{16\pi G}\int d^2xe\left(\frac{r^2}{\ell^2}+g^{rr}\right),
\\S_{\text{finite}}&=-\frac{1}{16\pi G}\int d^2xer^2g^{\mu\nu}\mathcal{L}_UW_\mu\mathcal{L}_UW_\nu\,,
\ea
\ee
where $N_M=\p_Mr,V^M=-\delta^M_r,U^\mu=g^{r\mu}$ and $W_\mu=g_{r\mu}$. The action $S_{\text{ext}}$ is needed to remove normal derivatives of the variations; $\tilde S_{\text{ext}}$ cancels variations of stress tensors and removes the divergence of the variations. The last finite action $S_{\text{finite}}$ is added to make the conjugate stress tensors simpler. Other finite local boundary actions can change contact terms but not the nonlocal kernels computed below. 
After adding the above boundary actions and using integration by parts, the variation of the renormalized action $S_{\text{ren}}=S_{\text{bulk}}+S_{\text{ext}}+\tilde S_{\text{ext}}+S_{\text{finite}}$ is given by
\be\label{dS:ren}
\delta S_{\text{ren}}=\frac{1}{16\pi G}\int d^2xe\left(T_\tau^\mu\delta\tau_\mu+T^\mu_e\delta e_\mu\right)\,,
\ee
where
\be
T_\tau^\mu=M_0v^\mu+2(\mathcal{A}-\Lambda N_0)e^\mu\,,\quad T_e^\mu=M_0e^\mu-2N_0v^\mu
\ee
with $\mathcal{A}=\mathcal{L}_vK_\tau+\mathcal{L}_eK$. The variational principle identifies the sources $\tau_\mu ,e_\mu$ and their respective conjugate operators $T^\mu_\tau,T^\mu_e$. In Euclidean signature,  interior regularity relates normalizable data to the sources  and determines the Euclidean response.
Lorentzian regularity does not fix the normalizable
solution by itself.  In order to fully determine the solution, one needs to refine the boundary condition \cite{Balasubramanian:1998sn,Skenderis:2008dh,Skenderis:2008dg}. Different boundary conditions lead to different kinds of propagators, but they should satisfy the same Ward identities if the boundary theory features diffeomorphism invariance. Furthermore, different propagators can be attributed to different choices of integration contour in   momentum space, as in ordinary QFT. As has been done in previous sections, we will first work in the Euclidean signature to derive the Euclidean stress tensor correlators consistent with the highest weight representation.
Then we will go to Lorentzian signature to see how the flipped Feynman propagators are compatible with the Ward equations.

Before discussing propagators, we first study the symmetry of the renormalized action. The diffeomorphism which preserves the asymptotic behavior of the metric \eqref{expand-h} is generated by
\be\ba
\chi^r&=r\Omega+\chi_{(0)}^r+r^{-1}\chi_{(1)}^r+O(r^{-2})\,,\\
\chi^\mu&=\chi_{(0)}^\mu+r^{-1}\chi_{(1)}^\mu+r^{-2}\chi_{(2)}^\mu+O(r^{-3})\,,
\ea
\ee
where $\Omega,\chi_{(0)}^\mu$ and $\chi_{(1)}^\mu$ generate boundary Weyl transformations, diffeomorphisms and local Lorentz boosts respectively. The gauge condition $g_{rr}=0$ implies $\tau_\mu\chi^\mu_{(1)}=0$.
Under the action of $\chi$, one finds
\be\ba\label{delta:chi-bdy}
\delta_\chi\tau_\mu=&\Omega\tau_\mu+\mathcal{L}_{\chi_{(0)}}\tau_\mu+\lambda e_\mu \,,\\
\delta_\chi e_\mu&=\Omega e_\mu+\mathcal{L}_{\chi_{(0)}} e_\mu+\lambda\Lambda\tau_{\mu}\,,
\ea
\ee
where $\lambda=e_\nu\chi^\nu_{(1)}$.
 Plugging \eqref{delta:chi-bdy} into \eqref{dS:ren}, we find
 \be\ba\label{delta:Sren}
 \delta_\chi S_{\text{ren}}=&\frac{1}{8\pi G}\int d^2xe(\lambda\mathcal{A}-\mathcal{W}_1\tau_\mu\chi^\mu_{(0)}+\mathcal{W}_2e_\mu\chi^\mu_{(0)})
 \\&+\frac{1}{16\pi G}\int d^2x\p_\mu(eT^\mu_\tau\tau_\nu\chi^\nu_{(0)}+eT^\mu_ee_\nu\chi^\nu_{(0)})\,,
 \ea
 \ee
 where $\mathcal{W}_1,\mathcal{W}_2$ are given by \eqref{Ward:AdS}.
Therefore, in the present counterterm scheme, the renormalized on-shell action is invariant under boundary diffeomorphisms and Weyl transformations.
The variation under a local boundary boost is proportional to $\mathcal A$. In the flat limit, $\mathcal A$ coincides with the Carroll boost anomaly identified in \cite{Hartong:2025jpp,Hartong:2026rbr}. For asymptotically flat three-dimensional gravity, this anomaly satisfies the Wess--Zumino consistency conditions and cannot be removed by a local diffeomorphism invariant boundary counterterm. At finite $\Lambda$, the variation proportional to $\mathcal A$ is the Lorentz representative of the mixed Weyl--Lorentz anomaly. In other words, the Lorentz boost anomaly can be transformed into the Weyl anomaly with the addition of the following action: 
\be\label{Sshift}
S_{\text{shift}}=\frac{1}{16\pi G}\int d^2xe\left(K_\tau^2-\frac{K^2}{\Lambda}\right)\,.
\ee
Plugging \eqref{delta:chi-bdy} into \eqref{Sshift} and using integration by parts, we get
\be\label{delta:shift}
\delta_\chi S_{\text{shift}}=-\frac{1}{16\pi G}\int d^2xe\left(2\lambda\mathcal{A}-\Omega R[h^{(-2)}]\right)\,,
\ee
where
\be
R[h^{(-2)}]=-2\left(\mathcal{L}_eK_\tau+K_\tau^2+\frac{\mathcal{L}_vK-K^2}{\Lambda}\right)
\ee
is the Ricci scalar of the boundary metric $h^{(-2)}_{\mu\nu}$. Combining \eqref{delta:Sren} with \eqref{delta:shift}, the total action is invariant under the Lorentz boost and we recover the ordinary Weyl anomaly term.

The phase space \eqref{phasespace} corresponds to setting
\be\ba\label{rel2}
e_u&=0\,,\quad e_\varphi=1\,,\quad\tau_u=1\,,\quad\tau_\varphi=0\,,\\
M_0&=\mathcal{M}\,,\quad N_0=-\mathcal{N}\,.
\ea
\ee
With this choice, the stress tensors are
\be\label{str-MN}
T_\tau^u=-M_0\,,\quad T_\tau^\varphi=-\frac{2N_0}{\ell^2}\,,\quad T_e^u=2N_0\,,\quad T_e^\varphi=M_0\,.
\ee
We expand \eqref{generalmet} around the global vacuum as follows
\be\ba
e_u&=s\mathfrak{e}_u\,,\quad e_\varphi=1+s\mathfrak{e}_\varphi\,,\quad\tau_u=1+s\mathfrak{t}_u\,,\quad\tau_\varphi=s\mathfrak{t}_\varphi\,,\\
M_0&=-1+sM^{(1)}+O(s^2)\,,\quad N_0=s N^{(1)}+O(s^2)
\ea
\ee
with $s$ being a small parameter.
At linearized order in $s$, equations \eqref{Ward:AdS} become
\be\ba\label{linear-ward}
{}&\frac{1}{2}\p_u M^{(1)}+\Lambda\p_\varphi N^{(1)}+(\p_\varphi^3+\p_{\varphi})\mathfrak{e}_u-\p_u(\p_{\varphi}^2+1)\mathfrak{e}_\varphi+\p_u\p_\varphi(\p_\varphi\mathfrak{t}_u-\p_u\mathfrak{t}_\varphi)=0\,,\\
{}&\p_uN^{(1)}+\frac{1}{2}\p_{\varphi}M^{(1)}+\p_u\mathfrak{t}_\varphi-\p_\varphi\mathfrak{t}_u=0\,.
\ea
\ee
If we let
\be
M^{(1)}=2(L^{(1)}+\bar L^{(1)})\,,\quad N^{(1)}=-\ell(L^{(1)}-\bar L^{(1)})\,,
\ee
linearized equations \eqref{linear-ward} can be rewritten as
\be\ba\label{linear-ward2}
2\left(\p_u-\frac{1}{\ell}\p_\varphi\right)L^{(1)}&= (\p_{\varphi}^2+1)(\p_u\mathfrak{e}_\varphi-\p_\varphi \mathfrak{e}_u)+\left(\p_u\p_\varphi+\frac{1}{\ell}\right)(\p_u\mathfrak{t}_\varphi-\p_\varphi\mathfrak{t}_u)\,,\\
2\left(\p_u+\frac{1}{\ell}\p_\varphi\right){\bar L}^{(1)}&= (\p_{\varphi}^2+1)(\p_u\mathfrak{e}_\varphi-\p_\varphi \mathfrak{e}_u)+\left(\p_u\p_\varphi-\frac{1}{\ell}\right)(\p_u\mathfrak{t}_\varphi-\p_\varphi\mathfrak{t}_u)\,.
\ea
\ee
The above equations can be solved using the Green's function method. As in the previous
discussion, the equations are easier to solve in Euclidean signature. Setting $u=-iy$, the Green function of the operator $\p_w\p_{\bar w}$ with $w=\frac{y}{\ell}+i\varphi,\bar w=\frac{y}{\ell}-i\varphi$ is given by
\be
\mathcal G_E(w_1,w_2)=\frac{2}{\pi\ell}\ln|2\sinh\frac{w_{12}}{2}|\,,\quad \p_{w_1}\p_{\bar w_1}\mathcal G_E(w_1,w_2)=\delta(y_{12})\delta_{2\pi}(\varphi_{12})\,.
\ee
Note that \eqref{linear-ward2} can be written in the form
\be
\p_{\bar w}L^{(1)}=-\frac{i\ell}{4}S_+\,,\quad \p_{  w}{\bar L}^{(1)}=-\frac{i\ell}{4}S_-\,,
\ee
where $S_\pm$ are the right hand sides of \eqref{linear-ward2}.
Using the Green function, it is easy to write down the solutions
\be
L^{(1)}(x_1)=-\frac{i\ell}{4}\int d^2x_2\p_{w_1}\mathcal G_E(x_1,x_2)S_+(x_2)\,,\quad {\bar L}^{(1)}(x_1)=-\frac{i\ell}{4}\int d^2x_2\p_{\bar w_1}\mathcal G_E(x_1,x_2)S_-(x_2)\,.
\ee
With all the results we have, we now compute the connected stress tensor correlators. Local contact terms from the explicit source dependence of the stress tensors are not displayed. The two independent correlators are given by
\be\ba\label{holoTT}
\langle T_\tau^u(x_1)T_e^u(x_2)\rangle&=-2\langle M_0(x_1)N_0(x_2)\rangle=-16\pi G\frac{\delta M_0(x_1)}{\delta e_u(x_2)}=-32\pi G\frac{\delta(L^{(1)}(x_1)+{\bar L}^{(1)}(x_1))}{\delta\mathfrak{e}_u(x_2)}
\\&=3G\left(\frac{1}{\sinh^4\frac{w_{12}}{2}}-\frac{1}{\sinh^4\frac{\bar w_{12}}{2}}\right)\,,\\
\langle T_\tau^u(x_1)T_\tau^u(x_2)\rangle&=\langle M_0(x_1)M_0(x_2)\rangle=-16\pi G\frac{\delta M_0(x_1)}{\delta\tau_u(x_2)}=-32\pi G\frac{\delta(L^{(1)}(x_1)+{\bar L}^{(1)}(x_1))}{\delta\mathfrak{t}_u(x_2)}
\\&=3G\ell^{-1}\left(\frac{1}{\sinh^4\frac{w_{12}}{2}}+\frac{1}{\sinh^4\frac{\bar w_{12}}{2}}\right)\,.
\ea
\ee
Combining \eqref{rel1}, \eqref{rel2}, \eqref{str-MN} with \eqref{holoTT}, we get
\be
\langle L(x_1)L(x_2)\rangle=\frac{3G}{4\ell\sinh^4\frac{w_{12}}{2}}\,,\quad \langle {\bar L}(x_1){\bar L}(x_2)\rangle=\frac{3G}{4\ell\sinh^4\frac{\bar w_{12}}{2}}\,.
\ee
This is consistent with correlators of stress tensors in the highest weight representation. To obtain CFT correlators in the flipped representation, we need to work in Lorentzian signature. For $x^\pm=\frac{u}{\ell}\pm\varphi$, the Green functions of $\p_u\pm\ell^{-1}\p_\varphi$ are not unique. This is analogous to the existence of different types of propagators in QFT. In momentum space, this is reflected in the choice of integration contour. To solve for $L^{(1)}$  and $\bar L^{(1)}$ using \eqref{linear-ward2}, we first find Green functions for operators $\p_u\pm\frac{1}{\ell}\p_\varphi$ which satisfy
\be\label{Green}
\left(\p_{u_1}\pm\frac{1}{\ell}\p_{\varphi_1}\right)\mathcal G_\mp(u_{12},\varphi_{12})=\delta(u_{12})\delta_{2\pi}(\varphi_{12})\,.
\ee
For the left-moving Green function $\mathcal G_+$, we choose the solution to be
\be
\mathcal G_+(u_{12},\varphi_{12})=-\frac{i}{4\pi}\cot\frac{x^+_{12}-i0^+ u_{12}}{2}\,.
\ee
 The displayed $i0^+$ term encodes the boundary condition
that selects this Green function.
\eqref{Green} can be checked using
\be\ba
\cot\frac{x^+_{12}-i0^+ u_{12}}{2}&=\sum_{n=-\infty}^\infty\frac{2}{x_{12}^+-i0^+ u_{12}+2\pi n}
\\&=\sum_{n=-\infty}^\infty\left[\text{PV}\frac{2}{x_{12}^++2\pi n}+2\pi i\delta(x_{12}^++2\pi n)\text{sign}(u_{12})\right]
\\&=\text{PV}\left[\cot\frac{x_{12}^+}{2}\right]+2\pi i\sum_n\delta(x_{12}^++2\pi n)\text{sign}(u_{12})\,.
\ea
\ee
Consequently,
\be
\left(\p_{u_1}-\frac{1}{\ell}\p_{\varphi_1}\right)\mathcal G_+(u_{12},\varphi_{12})=\sum_n\delta(x_{12}^++2\pi n)\delta(u_{12})=\delta(u_{12})\delta_{2\pi}(\varphi_{12})\,.
\ee
For the right-moving sector, we claim that the Green function of $\p_u+\frac{1}{\ell}\p_\varphi$ that is relevant for the Feynman propagator in the highest weight representation is given by
\be
\mathcal G_-(u_{12},\varphi_{12})=-\frac{i}{4\pi}\cot\frac{x_{12}^--i0^+ u_{12}}{2}\,,
\ee
while the one relevant for the flipped representation is
\be
\mathcal G^{\text{flip}}_-(u_{12},\varphi_{12})=\frac{i}{4\pi}\cot\frac{x_{12}^-+i0^+ u_{12}}{2}\,.
\ee
\paragraph{Highest weight representation}
Using $\mathcal G_+$ and $\mathcal G_-$, we can compute correlators of stress tensors as follows
\be
\ba
\langle \mathcal TT^u_\tau(x_1)T^u_e(x_2)\rangle&=16\pi Gi(\p_{\varphi_2}^3+\p_{\varphi_2})(\mathcal G_+(u_{12},\varphi_{12})+\mathcal G_-(u_{12},\varphi_{12}))
\\&=3G\left(\frac{1}{\sin^4\frac{x^+_{12}-i0^+ u_{12}}{2}}-\frac{1}{\sin^4\frac{x^-_{12}-i0^+ u_{12}}{2}}\right)\,,\\
\langle \mathcal TT^u_\tau(x_1)T^u_\tau(x_2)\rangle&=3G\ell^{-1}\left(\frac{1}{\sin^4\frac{x^+_{12}-i0^+ u_{12}}{2}}+\frac{1}{\sin^4\frac{x^-_{12}-i0^+ u_{12}}{2}}\right)\,,
\ea
\ee
  As a consequence, we have
\be
\langle \mathcal TL(x_1)L(x_2)\rangle=\frac{3G}{4\ell\sin^4\frac{x^+_{12}-i0^+ u_{12}}{2}}\,,\quad \langle \mathcal T{\bar L}(x_1){\bar L}(x_2)\rangle=\frac{3G}{4\ell\sin^4\frac{x^-_{12}-i0^+ u_{12}}{2}}\,.
\ee
This agrees with the highest weight Feynman propagators \eqref{Feyn-HW} using the normalization \eqref{CFT-convention}.

\paragraph{Flipped representation}
Using $\mathcal G_+,\mathcal G_-^{\text{flip}}$, the stress tensor propagators are computed to be
\be
\ba
\langle \mathcal TT^u_\tau(x_1)T^u_e(x_2)\rangle_F&=3G\left(\frac{1}{\sin^4\frac{x^+_{12}-i0^+ u_{12}}{2}}+\frac{1}{\sin^4\frac{x^-_{12}+i0^+ u_{12}}{2}}\right)\,,\\
\langle \mathcal TT^u_\tau(x_1)T^u_\tau(x_2)\rangle_F&=3G\ell^{-1}\left(\frac{1}{\sin^4\frac{x^+_{12}-i0^+ u_{12}}{2}}-\frac{1}{\sin^4\frac{x^-_{12}+i0^+ u_{12}}{2}}\right)\,.
\ea
\ee
As a consequence, we have
\be
\langle \mathcal TL(x_1)L(x_2)\rangle_F=\frac{3G}{4\ell\sin^4\frac{x^+_{12}-i0^+ u_{12}}{2}}\,,\quad \langle \mathcal T{\bar L}(x_1){\bar L}(x_2)\rangle_F=-\frac{3G}{4\ell\sin^4\frac{x^-_{12}+i0^+ u_{12}}{2}}\,.
\ee
The right-moving sector agrees with the flipped Feynman propagator \eqref{Feyn-flip} using \eqref{CFT-convention}. 

\paragraph{Flat holography}
The solution space in flat spacetime can be simply obtained by taking the  limit $\Lambda\to0$. However, the boundary $r\to\infty$ with $u$ fixed covers only the future null infinity $\mathcal{I}^+$ of the spacetime. As a result, the flat limit of \eqref{dS:ren} gives the contribution from $\mathcal{I}^+$ to the complete variation of the renormalized action 
\be
\delta S_{\text{ren}}^{\text{flat}}=\Theta_{\mathcal I^+}+\Theta_{\mathcal I^-}+\Theta_{\text{corner}}\,,
\ee
where matching conditions and the corner prescription remain to be specified. In the flat limit, the  relation we have is
\be
\lim_{\Lambda\to0}\delta S_{\text{ren}}=\Theta_{\mathcal I^+}\,.
\ee
Since there are no bulk degrees of freedom for pure three dimensional Einstein gravity, boundary gravitons are localized at each boundary. With the state and the corresponding Green function prescription
specified, $\Theta_{\mathcal I^+}$ determines the stress tensor
response at future null infinity.

To compute stress tensor correlators, we need to solve \eqref{linear-ward2} with $\Lambda=0$. This amounts to finding a Green function for $\p_u$. The one which gives the Feynman propagator is
\be
\mathcal G_{\text{flat}}(x_1,x_2)=-\frac{i}{4\pi}\cot\frac{\varphi_{12}-i0^+ u_{12}}{2}\,.
\ee
Then we have
\be
\langle\mathcal T \mathcal M_{\text{flat}}(x_1)\mathcal N_{\text{flat}}(x_2)\rangle=\frac{1}{2}\langle\mathcal T T^u_\tau(x_1)T^u_e(x_2)\rangle=\frac{3G}{\sin^4\frac{\varphi_{12}-i0^+ u_{12}}{2}}\,.
\ee
It is not difficult to show that this is the highest-weight Feynman propagator
for CCFT$_2$. The $NN$ correlator can be computed similarly and agrees with the field theory result. Note that the tree-level calculation here does not include the quantum shifts of $c_{\mathcal L}$ obtained from orbit quantization.
 
 \subsection{Coupling flat gravity to a massless scalar}
We close this section with a brief discussion about flat Einstein gravity coupled to a massless scalar and examine the local potential $\Theta_{\mathcal{I}^+}$. The bulk action is given by
 \be
 S_{\text{bulk}}=\frac{1}{16\pi G}\int d^3x\sqrt{-g}(R-8\pi G(\p\Psi)^2)\,.
 \ee
Variation of the action gives two coupled equations of motion
\be\ba
E_{MN}=R_{MN}-\frac{1}{2}g_{MN}R-8\pi GT_{MN}=0\,,\quad \square\Psi=0\,,
\ea
\ee
where
\be
T_{MN}=\p_M\Psi\p_N\Psi-\frac{1}{2}g_{MN}(\p\Psi)^2\,.
\ee
We use the asymptotic form \eqref{expand-h} for the metric in Bondi gauge, retaining the orders needed below, and expand the scalar field as
\be
\Psi=r^{-1/2}(\psi_0+r^{-1}\psi_1+\cdots)\,.
\ee
The leading coefficient $\psi_0$ is not constrained by the equations of motion and is therefore free data. Moreover, it can be shown that only $\psi_0$ and $\delta\psi_0$ contribute to the finite scalar boundary term in the on-shell variation of $S_{\rm bulk}$.
We only need to solve $E_{MN}=0$ order by order in the same way as before. The boundary metric $h_{\mu\nu}^{(-2)}$ is degenerate so we can write it in terms of a covariant vector $e_\mu$ as
 $h_{\mu\nu}^{(-2)}=e_\mu e_\nu$. Then we can define contravariant vectors $e^\mu,v^\mu$ in the same way as \eqref{def-ev}. We retain the gauge \eqref{gauge}. Solving the Einstein equations then gives
\be
\ba
v^\mu h^{(1)}_{r\mu}+4\pi G\psi_0^2=0,\quad v^\mu h^{(-1)}_{\mu\nu}=2K \tau_\nu+\mathcal{L}_v \tau_\nu\,,
\ea
\ee
as well as two Ward identities
\be\ba\label{Wardmatter}
\mathcal{W}'_1\equiv& \left(\frac{1}{2}\mathcal{L}_v-K\right)(M_0+K_\tau^2+2\mathcal{L}_{  e}K_\tau-4\pi GK \psi_0^2 )
+\mathcal{L}_{  e}(\mathcal{L}_{  e}K+2KK_\tau)\\&
-K(\mathcal{L}_{  e}K_\tau-K_\tau^2)
-2\pi G(K\psi_0-2\mathcal{L}_v\psi_0)^2=0\,,\\
\mathcal{W}'_2\equiv&\mathcal{L}_v(N_0+\pi GK_\tau\psi_0^2)-2K(N_0-3\pi G\psi_0\mathcal{L}_{  e}\psi_0)-\frac{1}{2}\mathcal{L}_{  e}(M_0-4\pi G\psi_0\mathcal{L}_v\psi_0)\\
&-K_\tau(M_0-2\pi G\psi_0\mathcal{L}_v\psi_0)
-8\pi G\mathcal{L}_v\psi_0\mathcal{L}_{ e}\psi_0 =0\,.
\ea\ee
Using the same counterterms as in pure flat gravity \cite{Hartong:2025jpp} but with the backreaction from the matter field taken into consideration, the variation of the renormalized action at future null infinity is shown to be
\be\label{pre-sym}
\Theta_{\mathcal I^+}=\frac{1}{16\pi G}\int_{\mathcal{I}^+} d^2xe(\tilde T^\mu_\tau \delta\tau_\mu+\tilde T^\mu_e\delta e_\mu+J_\psi\delta\psi_0)
\ee
with
\be\ba
\tilde T^\mu_\tau&=(M_0-4\pi GK\psi_0^2)v^\mu+2\mathcal A e^\mu
\\\tilde T^{\mu}_e&=(M_0-8\pi G\psi_0\mathcal{L}_v\psi_0) e^\mu-2(N_0+\pi G\psi_0^2K_\tau-2\pi G\psi_0\mathcal{L}_{ e}\psi_0)v^{\mu},
\\J_\psi&=8\pi G(K\psi_0-2\mathcal{L}_v\psi_0)\,.
\ea
\ee
 The presymplectic potential \eqref{pre-sym} is not integrable. Equivalently, $\delta\Theta_{\mathcal I^+}\neq0$. To prove this, we note that
 \be
 eJ_\psi=8\pi G[-2ev^\mu\p_\mu\psi_0+(\p_ue_\varphi-\p_\varphi e_u)\psi_0]
 \ee
 is independent of $\tau_\mu$, i.e. $\frac{\delta(eJ_\psi)}{\delta\tau_\mu}=0$. However, the variation of $e\tilde T^\mu_\tau$ with respect to $\psi_0$ is nontrivial due to the equations \eqref{Wardmatter}. Therefore,
 \be
 \frac{\delta(e\tilde T^\mu_\tau)(x_1)}{\delta\psi_0(x_2)}\neq\frac{\delta(eJ_\psi)(x_2)}{\delta\tau_\mu(x_1)}\,.
 \ee
This non-commutativity does not occur in pure flat gravity. The reason is that  coupling gravity to a matter field introduces bulk degrees of freedom, and matter flux can flow out through $\mathcal I^+$ when the source $\psi_0$ is turned on. As a result, $\mathcal I^+$ is a leaky boundary. A well defined variational
principle should also include $\mathcal I^-$ and the relevant matching at the corner. The inclusion of those additional contributions is expected to restore closure.

\section{Conclusions}\label{sec:con}
Standard comparisons between gravitational calculations in AdS and observables in the dual CFT are usually formulated in a highest weight representation. 
 It is then puzzling how highest
weight observables in Flat$_3$/CCFT$_2$ holography can be obtained from AdS$_3$/CFT$_2$ through
a flat limit, even though this limit is straightforward at the level of the bulk phase space. This suggests that the classical geometry alone does not fully determine the representation or the state.  Indeed, preparing a state also requires a choice of contour in the path integral.
In this paper, we first studied how the choice of representation
affects stress tensor correlators in CFT$_2$ and their UR limits. We then examined how the different choices are implemented in
AdS$_3$ gravity.

On the field theory side, CFT$_2$ stress tensor correlators in the highest weight representation are well defined in the domain $\mathcal{C}_1$. The flipped correlators instead converge in $\mathcal{C}_2$, which does not overlap with $\mathcal{C}_1$. In particular, they are not well defined on the ordinary Euclidean slice. 
 In the barred sector, the Feynman propagators for the two representations differ in both
their overall sign and their $i0^+$ prescription, yet they satisfy the same Ward equation. In the UR limit, the flipped correlators give   the highest weight CCFT$_2$ correlators. For the UR limit of the ordinary highest weight correlators to remain finite, both $c+\bar c$ and $c-\bar c$ must stay finite. This implies $c_M=0$. The finite value of $c+\bar c$ survives the limit and remains external data from the CCFT$_2$ perspective.
 By contrast, the induced vacuum conditions \eqref{condition:induced} do not suffice to determine  universal expressions for the stress tensor correlators. 

We then studied how to reproduce the flipped correlators from AdS$_3$ gravity. Coadjoint orbit quantization gives an effective action for the boundary graviton modes. As shown in \cite{Cotler:2018zff}, the Euclidean stress tensor correlator can be computed exactly for a generic normal orbit within this Gaussian theory. The result selects the highest weight prescription. Motivated by the field theory calculation,  we worked in Lorentzian signature and adopted a
first-order formulation. We defined the reference states through annihilation conditions on the
boundary graviton modes. Different choices of these conditions lead to different stress tensor
correlators. The flipped correlators follow from the  state defined by \eqref{flip-nu}.   For the
generic normal orbits covered by this construction, the resulting correlators agree with those in a primary state of the corresponding representation. The central charges are shifted by $(1,1)$ in the highest weight representation and by $(1,-1)$ in the flipped representation. For the vacuum orbit, the shifts become $(+13,+13)$ and $(+13,-13)$ for the two representations respectively, as follows from the comparison between the torus partition function and the Virasoro character. Under the UR limit, the flipped correlators and the quantum corrections to the central charges agree with
the highest weight  BMS$_3$ results of \cite{Merbis:2019wgk}.  The correlators in the two representations can also be understood as different pole prescriptions for the inverse of the quadratic Lorentzian kernel.

Finally, we  considered the holographic renormalization of pure AdS$_3$ gravity in Bondi gauge. At the classical level, we solved the Einstein equations and identified a consistent Dirichlet variational problem. The geometric data are encoded in the Ward identities \eqref{Ward:AdS}. When expanding the solution around the vacuum, these identities become the Ward equations obeyed by the stress tensor propagators. In Lorentzian signature, a contour must be specified to solve these equations unambiguously. We showed explicitly that the Feynman
propagators in both the highest weight and flipped representations are compatible with the same Ward identities and can be reproduced by a proper choice of the Green function.

The flat limit of Bondi AdS$_3$ gives Flat$_3$ spacetime. However, the limit of $\delta S_{\text{ren}}$ should be identified with $\Theta_{\mathcal I^+}$,   the presymplectic potential at $\mathcal{I}^+$, rather than a complete variation. In pure flat gravity, $\mathcal{I}^+$ describes the phase space localized at   future null infinity and can be used to compute the stress tensor correlators of the dual CCFT$_2$. When gravity is coupled to a massless field in an asymptotically flat spacetime, nontrivial matter flux can cross  the future null boundary. One must then either deal with a leaky boundary condition at $\mathcal{I}^+$ or include contributions from $\mathcal{I}^-$ with proper matching conditions at the corner.

\section*{Acknowledgments}
We would like to thank Jelle Hartong, Joan Sim\'on and Wei Song for helpful discussions. 
\appendix
 \section{Correlators in primary states}\label{app:A}
 In this appendix, we give correlators of stress tensors in  primary states. We will include the highest weight and flipped representations in CFT$_2$ and the highest weight representation in CCFT$_2$.
The primary state $|h\rangle_{HW}$ in the highest weight representation is defined as
\be
L_0|h\rangle_{HW}=h|h\rangle_{HW}\,,\quad L_{n>0}|h\rangle_{HW}=0\,.
\ee
The connected stress tensor correlator is given by
\be\ba\label{TT-h-HW}
\langle h|T(w_1)T(w_2)|h\rangle_{HW}&=\sum_{n>0}e^{-n(w_1-w_2)}\left(2nh+\frac{c}{12}(n^3-n)\right)
\\&=\frac{c}{32\sinh^4\frac{w_{12}}{2}}+\frac{h}{2\sinh^2\frac{w_{12}}{2}}\,,
\ea
\ee
where $\operatorname{Re}w_{12}>0$ is required.
Similarly, we define the primary state $|h\rangle_F$ in the flipped representation as
\be
L_0|h\rangle_F=h|h\rangle_F\,,\quad L_{n<0}|h\rangle_F=0\,.
\ee
As a result, the connected stress tensor correlator is given by
\be\ba\label{TT-h-F}
\langle h|T(w_1)T(w_2)|h\rangle_{F}&=\sum_{n<0}e^{-n(w_1-w_2)}\left(2nh+\frac{c}{12}(n^3-n)\right)
\\&=-\frac{c}{32\sinh^4\frac{w_{12}}{2}}-\frac{h}{2\sinh^2\frac{w_{12}}{2}}\,,
\ea
\ee
provided $\text{Re}\,w_{12}<0$ for the convergence of the summation. 

In CCFT$_2$, a primary state in the highest weight representation is given by
\be
\mathcal L_0|\Delta,\xi\rangle=\Delta|\Delta,\xi\rangle\,,\quad M_0|\Delta,\xi\rangle=\xi|\Delta,\xi\rangle\,,\quad M_{n>0}|\Delta,\xi\rangle=\mathcal L_{n>0}|\Delta,\xi\rangle=0\,.
\ee
Using the BMS$_3$ algebra, the connected two-point functions are computed to be
\be\ba\label{cor:CCFT-primary}
\langle M(u_1,\varphi_1)M(u_2,\varphi_2)\rangle&=0\,,\\
\langle M(u_1,\varphi_1)\mathcal L(u_2,\varphi_2)\rangle&=\frac{c_M}{32\sin^4\frac{\varphi_{12}-i0^+}{2}}-\frac{\xi}{2\sin^2\frac{\varphi_{12}-i0^+}{2}}\,,\\
\langle \mathcal L(u_1,\varphi_1)\mathcal L(u_2,\varphi_2)\rangle&=\frac{c_{\mathcal{L}}}{32\sin^4\frac{\varphi_{12}-i0^+}{2}}-\frac{\Delta}{2\sin^2\frac{\varphi_{12}-i0^+}{2}}\,,
\ea
\ee
where $\mathcal L=N-u\p_\varphi M$.
 
\section{Flipped torus partition function and regularization} 
\label{appB}
The vacuum torus partition function of AdS$_3$ gravity may be written formally as \cite{Maloney:2007ud,Giombi:2008vd}
\be\label{toruspart}
\mathcal{Z}_{\rm vac}
=\mathcal{N}e^{-S_{\rm cl}}
\left[\det{}'(\partial\bar\partial)\right]^{-\frac12}\,,
\ee
where $S_{\rm cl}$ is the Euclidean action evaluated on the classical
saddle and $\mathcal N$ is a normalization constant. The
prime indicates the omission, in each chiral sector, of the spatial
Fourier modes $n=-1,0,1$ associated with the
$PSL(2,\mathbb{R})\times PSL(2,\mathbb{R})$ vacuum-orbit stabilizer.
Let $\sigma=\frac{\theta+i\beta}{2\pi}$, with $\beta>0$, be the modular parameter such that the torus identifications are given by
\be
(\tau,\varphi)\sim(\tau,\varphi+2\pi)\sim(\tau+\beta,\varphi+\theta)\,.
\ee
We now isolate the determinant contribution, which is relevant for the
one-loop correction and given by
\be\label{Z1loop}
\log\mathcal{Z}_{\rm det}
=-\frac12
\sum_{\substack{m\in\mathbb Z\\
n\in\mathbb Z\setminus\{-1,0,1\}}}
\log\!\left[(m-n\sigma)(m-n\bar\sigma)\right]
\ee
with $\bar\sigma=\frac{\theta-i\beta}{2\pi}$.
Again, we will focus on the barred sector.  Differentiating \eqref{Z1loop} with respect to
$\bar\sigma$ and summing over $m$, we get
\be\label{barred-det-derivative}
\partial_{\bar\sigma}\log\mathcal{Z}_{\rm det}
=-\pi\sum_{n=2}^{\infty}
n\cot(\pi n\bar\sigma)\,.
\ee
This infinite sum requires regularization, which can be done by rewriting \eqref{barred-det-derivative} in the following way
\be
-\pi\sum_{n=2}^{\infty}
n\cot(\pi n\bar\sigma)=-\pi\sum_{n=2}^\infty n[\cot(\pi n\bar\sigma)+\iota i]+\iota\pi i\sum_{n=2}^\infty n 
\ee
where $\iota=\text{sign}(\operatorname{Im}\bar\sigma)$. In this way of writing, the first summation on the right hand side is convergent and the second summation can be evaluated by zeta regularization. In the end, we have
\be\label{sumregularize}
-\pi\sum_{n=2}^{\infty}
n\cot(\pi n\bar\sigma)= \iota \pi i\left(-\frac{13}{12}+\sum_{n=2}^\infty\frac{2n\bar q^{-\iota n}}{1-\bar q^{-\iota n}}\right)\,,\quad \bar q=e^{-2\pi i\bar\sigma}\,.
\ee
Integrating \eqref{sumregularize} over $\bar\sigma$ and exponentiating the result gives
\be\label{character}
\bar q^{\frac{13}{24}\iota}\prod_{n=2}^\infty\frac{1}{1-\bar q^{-\iota n}}\,,
\ee
where we have absorbed the integration constant into $\mathcal{N}$.
\eqref{character} can be directly compared with the anti-holomorphic vacuum character in the two representations. Let $\Delta\bar c$ denote the  shift of the barred central charge induced by the one-loop determinant.
We have
\be\ba\label{character2}
\chi_{\text{vac}}^{\text{HW}}(\bar q,\Delta\bar c)&=\text{Tr}_{\bar{\mathcal{V}}_{\text{vac}}}^{\text{HW}}\bar q^{\bar L_0-\frac{\Delta\bar c}{24}}=\bar q^{-\frac{\Delta\bar c}{24}}\prod_{n=2}^\infty\frac{1}{1-\bar q^n}\,,\\
\chi_{\text{vac}}^{\text{LW}}(\bar q,\Delta\bar c)&=\text{Tr}_{\bar{\mathcal{V}}_{\text{vac}}}^{\text{LW}}\bar q^{\bar L_0-\frac{\Delta\bar c}{24}}=\bar q^{-\frac{\Delta\bar c}{24}}\prod_{n=2}^\infty\frac{1}{1-\bar q^{-n}}\,.
\ea
\ee
Comparing \eqref{character} with \eqref{character2}, it is straightforward to see that $\iota=-1,\Delta\bar c=13$ for the highest weight representation and $\iota=1,\Delta\bar c=-13$ for the lowest weight representation (the flipped barred sector). 

Let us end by commenting on the domain of convergence. The series in \eqref{sumregularize} converges when $|\bar q|^{-\iota}<1$. On the Euclidean torus, one has $\bar\sigma=\sigma^*$ and $\operatorname{Im}\bar\sigma=-\frac{\beta}{2\pi}<0$.
We can further complexify the chiral chemical potentials and regard \(\sigma\) and \(\bar\sigma\) as independent variables. The ordinary torus trace converges in the regime \(\operatorname{Im}\sigma>0\), \(\operatorname{Im}\bar\sigma<0\) and the result agrees with the highest weight CFT$_2$ character. The flipped prescription instead takes \(\operatorname{Im}\bar\sigma>0\), outside the convergence domain of the Euclidean trace. The resulting expression is instead defined with a reversed barred polarization and reproduces the lowest-weight vacuum character.

\bibliographystyle{jhep}
\bibliography{main}

@article{Compere:2015knw,
    author = "Comp{\`e}re, G. and Mao, Pujian and Seraj, A. and Sheikh-Jabbari, M. M.",
    title = "{Symplectic and Killing symmetries of AdS$_{3}$ gravity: holographic vs boundary gravitons}",
    eprint = "1511.06079",
    archivePrefix = "arXiv",
    primaryClass = "hep-th",
    reportNumber = "IPM-P-2015-072",
    doi = "10.1007/JHEP01(2016)080",
    journal = "JHEP",
    volume = "01",
    pages = "080",
    year = "2016"
}

@article{Maldacena:1997re,
    author = "Maldacena, Juan Martin",
    title = "{The Large N limit of superconformal field theories and supergravity}",
    eprint = "hep-th/9711200",
    archivePrefix = "arXiv",
    doi = "10.1023/A:1026654312961",
    journal = "Int. J. Theor. Phys.",
    volume = "38",
    pages = "1113--1133",
    year = "1999"
}

@article{Gubser:1998bc,
    author = "Gubser, S. S. and Klebanov, Igor R. and Polyakov, Alexander M.",
    title = "{Gauge theory correlators from noncritical string theory}",
    eprint = "hep-th/9802109",
    archivePrefix = "arXiv",
    doi = "10.1016/S0370-2693(98)00377-3",
    journal = "Phys. Lett. B",
    volume = "428",
    pages = "105--114",
    year = "1998"
}

@article{Witten:1998qj,
    author = "Witten, Edward",
    title = "{Anti-de Sitter space and holography}",
    eprint = "hep-th/9802150",
    archivePrefix = "arXiv",
    doi = "10.4310/ATMP.1998.v2.n2.a2",
    journal = "Adv. Theor. Math. Phys.",
    volume = "2",
    pages = "253--291",
    year = "1998"
}

@article{Balasubramanian:1999re,
    author = "Balasubramanian, Vijay and Kraus, Per",
    title = "{A Stress tensor for Anti-de Sitter gravity}",
    eprint = "hep-th/9902121",
    archivePrefix = "arXiv",
    doi = "10.1007/s002200050764",
    journal = "Commun. Math. Phys.",
    volume = "208",
    pages = "413--428",
    year = "1999"
}

@article{deHaro:2000vlm,
    author = "de Haro, Sebastian and Solodukhin, Sergey N. and Skenderis, Kostas",
    title = "{Holographic reconstruction of space-time and renormalization in the AdS/CFT correspondence}",
    eprint = "hep-th/0002230",
    archivePrefix = "arXiv",
    doi = "10.1007/s002200100381",
    journal = "Commun. Math. Phys.",
    volume = "217",
    pages = "595--622",
    year = "2001"
}

@article{Skenderis:2002wp,
    author = "Skenderis, Kostas",
    title = "{Lecture notes on holographic renormalization}",
    eprint = "hep-th/0209067",
    archivePrefix = "arXiv",
    doi = "10.1088/0264-9381/19/22/306",
    journal = "Class. Quant. Grav.",
    volume = "19",
    pages = "5849--5876",
    year = "2002"
}

@article{Belavin:1984vu,
    author = "Belavin, A. A. and Polyakov, Alexander M. and Zamolodchikov, A. B.",
    title = "{Infinite Conformal Symmetry in Two-Dimensional Quantum Field Theory}",
    doi = "10.1016/0550-3213(84)90052-X",
    journal = "Nucl. Phys. B",
    volume = "241",
    pages = "333--380",
    year = "1984"
}

@article{Brown:1986nw,
    author = "Brown, J. David and Henneaux, Marc",
    title = "{Central Charges in the Canonical Realization of Asymptotic Symmetries: An Example from Three-Dimensional Gravity}",
    doi = "10.1007/BF01211590",
    journal = "Commun. Math. Phys.",
    volume = "104",
    pages = "207--226",
    year = "1986"
}

@article{Bondi:1962px,
    author = "Bondi, H. and van der Burg, M. G. J. and Metzner, A. W. K.",
    title = "{Gravitational waves in general relativity. VII. Waves from axisymmetric isolated systems}",
    doi = "10.1098/rspa.1962.0161",
    journal = "Proc. Roy. Soc. Lond. A",
    volume = "269",
    pages = "21--52",
    year = "1962"
}

@article{Sachs:1962wk,
    author = "Sachs, R. K.",
    title = "{Gravitational waves in general relativity. VIII. Waves in asymptotically flat space-time}",
    doi = "10.1098/rspa.1962.0206",
    journal = "Proc. Roy. Soc. Lond. A",
    volume = "270",
    pages = "103--126",
    year = "1962"
}

@article{Sachs:1962zza,
    author = "Sachs, R. K.",
    title = "{Asymptotic Symmetries in Gravitational Theory}",
    doi = "10.1103/PhysRev.128.2851",
    journal = "Phys. Rev.",
    volume = "128",
    pages = "2851--2864",
    year = "1962"
}

@article{Barnich:2006av,
    author = "Barnich, Glenn and Compere, Geoffrey",
    title = "{Classical central extension for asymptotic symmetries at null infinity in three spacetime dimensions}",
    eprint = "gr-qc/0610130",
    archivePrefix = "arXiv",
    doi = "10.1088/0264-9381/24/5/F01",
    journal = "Class. Quant. Grav.",
    volume = "24",
    pages = "F15--F23",
    year = "2007"
}

@article{Barnich:2010eb,
    author = "Barnich, Glenn and Troessaert, Cedric",
    title = "{Aspects of the BMS/CFT correspondence}",
    eprint = "1001.1541",
    archivePrefix = "arXiv",
    primaryClass = "hep-th",
    doi = "10.1007/JHEP05(2010)062",
    journal = "JHEP",
    volume = "05",
    pages = "062",
    year = "2010"
}

@article{Bagchi:2015wna,
    author = "Bagchi, Arjun and Grumiller, Daniel and Merbis, Wout",
    title = "{Stress tensor correlators in three-dimensional gravity}",
    eprint = "1507.05620",
    archivePrefix = "arXiv",
    primaryClass = "hep-th",
    reportNumber = "MIT-CTP-4694, TUW-15-13",
    doi = "10.1103/PhysRevD.93.061502",
    journal = "Phys. Rev. D",
    volume = "93",
    number = "6",
    pages = "061502",
    year = "2016"
}

@article{Bagchi:2009my,
    author = "Bagchi, Arjun and Gopakumar, Rajesh",
    title = "{Galilean Conformal Algebras and AdS/CFT}",
    eprint = "0902.1385",
    archivePrefix = "arXiv",
    primaryClass = "hep-th",
    doi = "10.1088/1126-6708/2009/07/037",
    journal = "JHEP",
    volume = "07",
    pages = "037",
    year = "2009"
}

@article{Bagchi:2012cy,
    author = "Bagchi, Arjun and Fareghbal, Reza",
    title = "{BMS/GCA Redux: Towards Flatspace Holography from Non-Relativistic Symmetries}",
    eprint = "1203.5795",
    archivePrefix = "arXiv",
    primaryClass = "hep-th",
    doi = "10.1007/JHEP10(2012)092",
    journal = "JHEP",
    volume = "10",
    pages = "092",
    year = "2012"
}

@article{Merbis:2019wgk,
    author = "Merbis, Wout and Riegler, Max",
    title = "{Geometric actions and flat space holography}",
    eprint = "1912.08207",
    archivePrefix = "arXiv",
    primaryClass = "hep-th",
    doi = "10.1007/JHEP02(2020)125",
    journal = "JHEP",
    volume = "02",
    pages = "125",
    year = "2020"
}

@article{Barnich:2014kra,
    author = "Barnich, Glenn and Oblak, Blagoje",
    title = "{Notes on the BMS group in three dimensions: I. Induced representations}",
    eprint = "1403.5803",
    archivePrefix = "arXiv",
    primaryClass = "hep-th",
    year = "2014"
}

@article{Barnich:2015uva,
    author = "Barnich, Glenn and Oblak, Blagoje",
    title = "{Notes on the BMS group in three dimensions: II. Coadjoint representation}",
    eprint = "1502.00010",
    archivePrefix = "arXiv",
    primaryClass = "hep-th",
    year = "2015"
}

@article{Cotler:2018zff,
    author = "Cotler, Jordan and Jensen, Kristan",
    title = "{A theory of reparameterizations for AdS$_3$ gravity}",
    eprint = "1808.03263",
    archivePrefix = "arXiv",
    primaryClass = "hep-th",
    doi = "10.1007/JHEP02(2019)079",
    journal = "JHEP",
    volume = "02",
    pages = "079",
    year = "2019"
}

@article{Parattu:2016trq,
    author = "Parattu, Krishnamohan and Chakraborty, Sumanta and Padmanabhan, T.",
    title = "{Variational Principle for Gravity with Null and Non-null boundaries: A Unified Boundary Counter-term}",
    eprint = "1602.07546",
    archivePrefix = "arXiv",
    primaryClass = "gr-qc",
    doi = "10.1140/epjc/s10052-016-3979-y",
    journal = "Eur. Phys. J. C",
    volume = "76",
    number = "3",
    pages = "129",
    year = "2016"
}

@article{Hartong:2025jpp,
    author = "Hartong, Jelle and Have, Emil and Nenmeli, Vijay and Oling, Gerben",
    title = "{Boundary Energy-Momentum Tensors for Asymptotically Flat Spacetimes}",
    eprint = "2505.05432",
    archivePrefix = "arXiv",
    primaryClass = "hep-th",
    month = "5",
    year = "2025"
}

@article{Hao:2021urq,
    author = "Hao, Peng-xiang and Song, Wei and Xie, Xianjin and Zhong, Yuan",
    title = "{BMS-invariant free scalar model}",
    eprint = "2111.04701",
    archivePrefix = "arXiv",
    primaryClass = "hep-th",
    doi = "10.1103/PhysRevD.105.125005",
    journal = "Phys. Rev. D",
    volume = "105",
    number = "12",
    pages = "125005",
    year = "2022"
}

@article{Bagchi:2023fbj,
    author = "Bagchi, Arjun and Dhivakar, Prateksh and Dutta, Sudipta",
    title = "{AdS Witten diagrams to Carrollian correlators}",
    eprint = "2303.07388",
    archivePrefix = "arXiv",
    primaryClass = "hep-th",
    doi = "10.1007/JHEP04(2023)135",
    journal = "JHEP",
    volume = "04",
    pages = "135",
    year = "2023"
}

@article{Alday:2024yyj,
    author = "Alday, Luis F. and Nocchi, Maria and Ruzziconi, Romain and Yelleshpur Srikant, Akshay",
    title = "{Carrollian amplitudes from holographic correlators}",
    eprint = "2406.19343",
    archivePrefix = "arXiv",
    primaryClass = "hep-th",
    doi = "10.1007/JHEP03(2025)158",
    journal = "JHEP",
    volume = "03",
    pages = "158",
    year = "2025"
}

@article{Simon:2024dwm,
    author = "Sim{\'o}n, Joan and Yu, Boyang",
    title = "{BMS$_{3}$ fermionic localization}",
    eprint = "2412.05038",
    archivePrefix = "arXiv",
    primaryClass = "hep-th",
    doi = "10.1007/JHEP04(2025)137",
    journal = "JHEP",
    volume = "04",
    pages = "137",
    year = "2025"
}

@article{Cotler:2024cia,
    author = "Cotler, Jordan and Jensen, Kristan and Prohazka, Stefan and Riegler, Max and Salzer, Jakob",
    title = "{Soft gravitons in three dimensions}",
    eprint = "2411.13633",
    archivePrefix = "arXiv",
    primaryClass = "hep-th",
    doi = "10.1007/JHEP07(2025)002",
    journal = "JHEP",
    volume = "07",
    pages = "002",
    year = "2025"
}

@article{Duval:2014uva,
    author = "Duval, C. and Gibbons, G. W. and Horvathy, P. A.",
    title = "{Conformal Carroll groups and BMS symmetry}",
    eprint = "1402.5894",
    archivePrefix = "arXiv",
    primaryClass = "gr-qc",
    doi = "10.1088/0264-9381/31/9/092001",
    journal = "Class. Quant. Grav.",
    volume = "31",
    pages = "092001",
    year = "2014"
}

@article{Duval:2014lpa,
    author = "Duval, C. and Gibbons, G. W. and Horvathy, P. A.",
    title = "{Conformal Carroll groups}",
    eprint = "1403.4213",
    archivePrefix = "arXiv",
    primaryClass = "hep-th",
    doi = "10.1088/1751-8113/47/33/335204",
    journal = "J. Phys. A",
    volume = "47",
    number = "33",
    pages = "335204",
    year = "2014"
}

@article{Duval:2014uoa,
    author = "Duval, C. and Gibbons, G. W. and Horvathy, P. A. and Zhang, P. M.",
    title = "{Carroll versus Newton and Galilei: two dual non-Einsteinian concepts of time}",
    eprint = "1402.0657",
    archivePrefix = "arXiv",
    primaryClass = "gr-qc",
    doi = "10.1088/0264-9381/31/8/085016",
    journal = "Class. Quant. Grav.",
    volume = "31",
    pages = "085016",
    year = "2014"
}

@article{Hartong:2015xda,
    author = "Hartong, Jelle",
    title = "{Gauging the Carroll Algebra and Ultra-Relativistic Gravity}",
    eprint = "1505.05011",
    archivePrefix = "arXiv",
    primaryClass = "hep-th",
    doi = "10.1007/JHEP08(2015)069",
    journal = "JHEP",
    volume = "08",
    pages = "069",
    year = "2015"
}

@article{Hartong:2015usd,
    author = "Hartong, Jelle",
    title = "{Holographic Reconstruction of 3D Flat Space-Time}",
    eprint = "1511.01387",
    archivePrefix = "arXiv",
    primaryClass = "hep-th",
    doi = "10.1007/JHEP10(2016)104",
    journal = "JHEP",
    volume = "10",
    pages = "104",
    year = "2016"
}

@article{Ciambelli:2019lap,
    author = "Ciambelli, Luca and Leigh, Robert G. and Marteau, Charles and Petropoulos, P. Marios",
    title = "{Carroll Structures, Null Geometry and Conformal Isometries}",
    eprint = "1905.02221",
    archivePrefix = "arXiv",
    primaryClass = "hep-th",
    reportNumber = "CPHT-RR025.052019, CPHT-RR010.022019",
    doi = "10.1103/PhysRevD.100.046010",
    journal = "Phys. Rev. D",
    volume = "100",
    number = "4",
    pages = "046010",
    year = "2019"
}

@article{Fareghbal:2013ifa,
    author = "Fareghbal, Reza and Naseh, Ali",
    title = "{Flat-Space Energy-Momentum Tensor from BMS/GCA Correspondence}",
    eprint = "1312.2109",
    archivePrefix = "arXiv",
    primaryClass = "hep-th",
    doi = "10.1007/JHEP03(2014)005",
    journal = "JHEP",
    volume = "03",
    pages = "005",
    year = "2014"
}

@article{Bagchi:2019xfx,
    author = "Bagchi, Arjun and Mehra, Aditya and Nandi, Poulami",
    title = "{Field Theories with Conformal Carrollian Symmetry}",
    eprint = "1901.10147",
    archivePrefix = "arXiv",
    primaryClass = "hep-th",
    doi = "10.1007/JHEP05(2019)108",
    journal = "JHEP",
    volume = "05",
    pages = "108",
    year = "2019"
}

@article{Bagchi:2014iea,
    author = "Bagchi, Arjun and Basu, Rudranil and Grumiller, Daniel and Riegler, Max",
    title = "{Entanglement entropy in Galilean conformal field theories and flat holography}",
    eprint = "1410.4089",
    archivePrefix = "arXiv",
    primaryClass = "hep-th",
    reportNumber = "TUW-14-14",
    doi = "10.1103/PhysRevLett.114.111602",
    journal = "Phys. Rev. Lett.",
    volume = "114",
    number = "11",
    pages = "111602",
    year = "2015"
}

@article{Jiang:2017ecm,
    author = "Jiang, Hongliang and Song, Wei and Wen, Qiang",
    title = "{Entanglement Entropy in Flat Holography}",
    eprint = "1706.07552",
    archivePrefix = "arXiv",
    primaryClass = "hep-th",
    doi = "10.1007/JHEP07(2017)142",
    journal = "JHEP",
    volume = "07",
    pages = "142",
    year = "2017"
}

@article{Aggarwal:2025hji,
    author = "Aggarwal, Ankit and Bagchi, Arjun and Detournay, Stephane and Grumiller, Daniel and Riegler, Max and Simon, Joan",
    title = "{Universal sectors of two-dimensional Carrollian CFTs}",
    eprint = "2508.05735",
    archivePrefix = "arXiv",
    primaryClass = "hep-th",
    reportNumber = "TUW-25-02, TUW-24-01",
    doi = "10.1007/JHEP11(2025)039",
    journal = "JHEP",
    volume = "11",
    pages = "039",
    year = "2025"
}

@article{Giombi:2008vd,
    author = "Giombi, Simone and Maloney, Alexander and Yin, Xi",
    title = "{One-loop Partition Functions of 3D Gravity}",
    eprint = "0804.1773",
    archivePrefix = "arXiv",
    primaryClass = "hep-th",
    doi = "10.1088/1126-6708/2008/08/007",
    journal = "JHEP",
    volume = "08",
    pages = "007",
    year = "2008"
}

@article{Maloney:2007ud,
    author = "Maloney, Alexander and Witten, Edward",
    title = "{Quantum Gravity Partition Functions in Three Dimensions}",
    eprint = "0712.0155",
    archivePrefix = "arXiv",
    primaryClass = "hep-th",
    doi = "10.1007/JHEP02(2010)029",
    journal = "JHEP",
    volume = "02",
    pages = "029",
    year = "2010"
}

@article{Hao:2022xhq,
    author = "Hao, Peng-Xiang and Song, Wei and Xiao, Zehua and Xie, Xianjin",
    title = "{BMS-invariant free fermion models}",
    eprint = "2211.06927",
    archivePrefix = "arXiv",
    primaryClass = "hep-th",
    doi = "10.1103/PhysRevD.109.025002",
    journal = "Phys. Rev. D",
    volume = "109",
    number = "2",
    pages = "025002",
    year = "2024"
}

@article{Alekseev:1988ce,
    author = "Alekseev, A. and Shatashvili, Samson L.",
    title = "{Path Integral Quantization of the Coadjoint Orbits of the Virasoro Group and 2D Gravity}",
    reportNumber = "LOMI-E-16-88",
    doi = "10.1016/0550-3213(89)90130-2",
    journal = "Nucl. Phys. B",
    volume = "323",
    pages = "719--733",
    year = "1989"
}

@article{Witten:1987ty,
    author = "Witten, Edward",
    title = "{Coadjoint Orbits of the Virasoro Group}",
    reportNumber = "PUPT-1061",
    doi = "10.1007/BF01218287",
    journal = "Commun. Math. Phys.",
    volume = "114",
    pages = "1",
    year = "1988"
}

@article{Balasubramanian:1998sn,
    author = "Balasubramanian, Vijay and Kraus, Per and Lawrence, Albion E.",
    title = "{Bulk versus boundary dynamics in anti-de Sitter space-time}",
    eprint = "hep-th/9805171",
    archivePrefix = "arXiv",
    reportNumber = "HUTP-98-A028, CALT-68-2171",
    doi = "10.1103/PhysRevD.59.046003",
    journal = "Phys. Rev. D",
    volume = "59",
    pages = "046003",
    year = "1999"
}

@article{Skenderis:2008dh,
    author = "Skenderis, Kostas and van Rees, Balt C.",
    title = "{Real-time gauge/gravity duality}",
    eprint = "0805.0150",
    archivePrefix = "arXiv",
    primaryClass = "hep-th",
    reportNumber = "ITFA-2008-15",
    doi = "10.1103/PhysRevLett.101.081601",
    journal = "Phys. Rev. Lett.",
    volume = "101",
    pages = "081601",
    year = "2008"
}

@article{Skenderis:2008dg,
    author = "Skenderis, Kostas and van Rees, Balt C.",
    title = "{Real-time gauge/gravity duality: Prescription, Renormalization and Examples}",
    eprint = "0812.2909",
    archivePrefix = "arXiv",
    primaryClass = "hep-th",
    reportNumber = "ITFA-2008-50",
    doi = "10.1088/1126-6708/2009/05/085",
    journal = "JHEP",
    volume = "05",
    pages = "085",
    year = "2009"
}

@article{Hartong:2026rbr,
    author = "Hartong, Jelle and Have, Emil and Nenmeli, Vijay and Oling, Gerben",
    title = "{The Energy-Momentum-News Complex near Future Null Infinity}",
    eprint = "2607.07872",
    archivePrefix = "arXiv",
    primaryClass = "hep-th",
    month = "7",
    year = "2026"
}
\end{document}